%% file: main.tex
\documentclass{article}

\usepackage[main,final]{neurips_2026}

\usepackage[utf8]{inputenc}
\usepackage[T1]{fontenc}
\usepackage{hyperref}
\hypersetup{hidelinks,pdftitle={PIS: Pose-Interpolation Smoothness for Skinning Weight Refinement},pdfauthor={Shaofeng Yin, Ting Lei, Yang Liu}}
\usepackage{url}
\usepackage{booktabs}
\usepackage{amsfonts}
\usepackage{amsmath}
\usepackage{amssymb}
\usepackage{nicefrac}
\usepackage{microtype}
\usepackage{xcolor}
\usepackage{graphicx}
\usepackage{subcaption}
\usepackage{algorithm}
\usepackage{algpseudocode}
\usepackage{amsthm}
\usepackage{float}
\usepackage{longtable}

\newtheorem{lemma}{Lemma}
\newtheorem{proposition}{Proposition}

\title{PIS: Pose-Interpolation Smoothness\\
for Skinning Weight Refinement}

\author{%
  Shaofeng Yin \quad Ting Lei \quad Yang Liu\thanks{Corresponding author. Code: \url{https://github.com/Fugtemypt123/PIS}.} \\
  Wangxuan Institute of Computer Technology, Peking University \\
  \texttt{yin\_shaofeng@stu.pku.edu.cn} \\
  \texttt{\{ting\_lei, yangliu\}@pku.edu.cn}
}

\begin{document}

\maketitle

\begin{abstract}
Modern automatic-rigging predictors (UniRig, Make-It-Animatable, RigNet) place a skeleton on a 3D mesh in seconds, but the resulting skinning weights can animate poorly. Linear-blend skinning (LBS) is non-linear in pose space, so noisy weights amplify into visible candy-wrapper artifacts---the surface twisting and contracting at joint bends---and volume collapse. ARAP-style remedies measure per-pose rigidity rather than explicitly matching cross-pose midpoints. We propose \emph{Pose-Interpolation Smoothness} (PIS), a self-supervised, training-free, test-time refiner: minimize the per-vertex gap between the deformation at the SO(3) midpoint of two random poses and the linear average of the two endpoint deformations. Polar projection of the arithmetic rotation mean realizes the exact geodesic midpoint in the bounded-angle regime; gradients are needed only with respect to the weights. Because PIS only re-tunes the weights LBS already consumes, it slots into any LBS-based pipeline---generative-3D outputs, automatic-rigging predictions, and the LBS pathways of game engines and AR/VR renderers---without touching shaders. On Objaverse-LVIS Balanced-102 (98 valid models, 51 LVIS categories), PIS reduces fragility (edge-stretch and normal-direction variances under random poses), ARAP energy, Jacobian anisotropy, and area distortion by $35.5\%$, $39.3\%$, $19.8\%$, and $43.2\%$ on average; $93.9\%$ of models improve on all four simultaneously, Wilcoxon $p<10^{-10}$. Additional tests cover RigAnything and Make-It-Animatable initializers, direct motion preservation on $270$ artist-painted rigs, and comparison with an independent SkinCells implementation. PIS changes weights only, not the skeleton or the runtime LBS operator.
\end{abstract}

\section{Introduction}
\label{sec:intro}

3D generation pipelines~\cite{xiang2024trellis,li2023instant3d,poole2023dreamfusion,lin2023magic3d,liu2023zero123,long2024wonder3d,shi2024mvdream,nichol2022pointe,jun2023shape,gao2022get3d} and scene representations, including neural radiance fields~\cite{mildenhall2020nerf,mueller2022instantngp} and Gaussian splatting~\cite{kerbl20233dgs}, have substantially reduced the cost of static 3D content. The next step---taking a generated mesh and bringing it to life under animation---remains uneven. Modern automatic rigging predictors~\cite{xu2020rignet,guo2025makeitanimatable,xu2025unirig,xu2022morig,liu2025riganything,song2025puppeteer} place a skeleton and propose initial skinning weights in seconds, but predicted weights can behave erratically on unfamiliar assets: insects, dragons, props, machinery. When such a mesh is driven by a real animation, the surface flickers, joints collapse, and limbs exhibit candy-wrapper artifacts. Noisy predicted skinning is an important obstacle between today's generative 3D output and animation-ready content for downstream avatar reconstruction~\cite{lei2024gart,kocabas2024hugs,hu2024gauhuman,li2024animatable} and dynamic scene synthesis~\cite{yang2024deformable,wu20244dgs}.

This problem cannot be attributed to the predictor alone. Linear-blend skinning (LBS)~\cite{magnenat1988jointdependent}, a widely used deformation operator in real-time renderers, is itself non-linear in pose space: rotating two joints to the average of their angles does not place a vertex at the average of the two endpoint positions. Example-based skinning methods fit deformation parameters from example poses~\cite{mohr2003building,wang2002multi}; with noisy predicted weights, mass leaking onto the wrong bone can amplify visible artifacts. The animation quality issue is therefore not solely a regression problem on the predictor side---it is also a deformation-quality problem on the LBS side. We target the weights while retaining the operator.

Three established directions address this problem, each with a specific limitation in our setting (generative-3D assets fed to LBS renderers). \emph{(i) Replace the operator}: dual-quaternion skinning (DQS)~\cite{kavan2007dqs,lee2014enhanced} blends rigid transformations using dual quaternions and is shipped in DCC tools and at Disney; it requires a DQS-capable runtime, whereas we retain existing LBS pathways. It also does not itself correct misassigned weights. \emph{(ii) Optimize deformation energies}: ARAP~\cite{sorkine2007arap} and pose-sampling weight refiners~\cite{eisemann2018skinningpatent,skincells2025} optimize deformation over poses; their objectives differ from explicitly matching midpoint deformations. In our matched experiment, ARAP-only optimization \emph{worsens} held-out ARAP energy on $26\%$ of test models. \emph{(iii) Train a larger predictor}~\cite{liu2025riganything,song2025puppeteer}: improving regression L1 against artist weights does not directly constrain the cross-pose interpolation residual.

\begin{figure}[!t]
\centering
\includegraphics[width=0.92\linewidth]{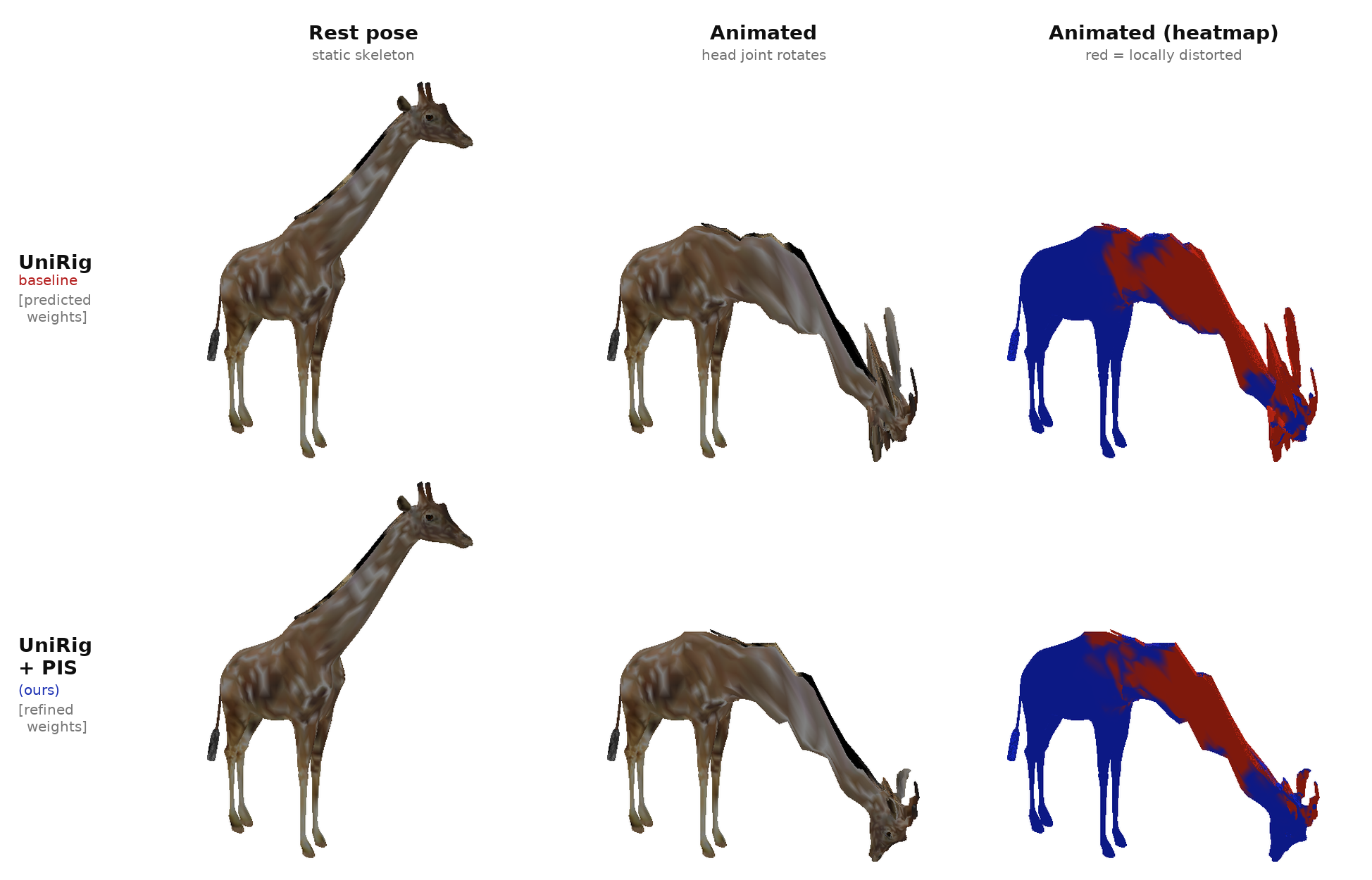}
\caption{\textbf{Isolating candy-wrapper.} Only the head joint rotates. Top: UniRig drags body mass onto the moving joint. Bottom: PIS-refined weights---body stays pinned, head rotates cleanly. Columns: rest / animated / edge-stretch heatmap (red = distorted).}
\label{fig:headline}
\end{figure}

In contrast to these directions, we retain LBS and the predictor, and ask whether a fully self-supervised loss can directly target the non-linearity LBS exhibits between poses rather than within them. The proposed approach samples two random poses, takes their geodesic midpoint, and measures how far the actual mid-pose deformation drifts from the linear average of the two endpoints; this residual is minimized with respect to the weights. The procedure penalizes the curvature of each vertex's deformation curve, with the goal of reducing artifacts caused by noisy weights; valid rigid trajectories can also have curvature. The resulting loss, Pose-Interpolation Smoothness (PIS), is differentiable in the weights, requires no ground truth, no training data, and no reference motion, and leaves the LBS evaluation pipeline entirely unchanged; it is a drop-in test-time refiner. Figure~\ref{fig:headline} concretely demonstrates the gap PIS closes: with only the head joint rotated, UniRig's predicted weights drag body mass onto the moving joint and create a visible tear at the neck (top row); under the same skeleton and the same LBS evaluation, PIS-refined weights keep the body pinned and the head rotates cleanly (bottom row). The rightmost column visualizes per-edge stretch, with red marking high distortion---PIS reduces mean edge stretch by $80\%$ on this asset.

PIS admits a second-order interpretation along pose-space geodesics (Sec.~\ref{sec:why}); per-pose ARAP instead measures spatial rigidity. These are different objectives, not a guarantee that every valid rigid trajectory should have zero PIS residual. We explicitly examine this distinction and test motion preservation. Alongside the loss we use a per-vertex fragility statistic to localize deformation variability.

The contributions of this paper are as follows.
\begin{itemize}\setlength{\itemsep}{2pt}
\item A self-supervised, training-free, test-time loss (PIS) that directly targets the cross-pose non-linearity of LBS, supported by a lemma identifying it as a Hessian estimator and a proposition characterizing its minimizers.
\item A per-vertex fragility statistic for localizing deformation variability (Sec.~\ref{sec:fragility}); separate rigid-invariant errors and direct trajectory diagnostics test deformation quality and motion preservation.
\item Comprehensive evaluation on Objaverse-LVIS Balanced-102 (98 models, 51 categories), with $19.8$--$43.2\%$ mean improvement across four geometric metrics and $93.9\%$ of models improving on all four ($p<10^{-10}$). A controlled study additionally shows that PIS does not move the per-(vertex,bone) L1 against artist GT---i.e., L1 agreement alone does not measure deformation quality.
\end{itemize}

\section{Related Work}
\label{sec:related}

We distinguish sources of \emph{input} weights, \emph{operator-side} alternatives to LBS, and \emph{weight-side} refiners. UniRig is a controlled primary initializer, not a methodological requirement; PIS accepts a fixed skeleton and an initial weight matrix.

\paragraph{(a) Predicted and analytic input weights.}
Learned predictors include RigNet~\cite{xu2020rignet}, MoRig~\cite{xu2022morig}, UniRig~\cite{xu2025unirig}, Make-It-Animatable~\cite{guo2025makeitanimatable}, RigAnything~\cite{liu2025riganything}, and Puppeteer~\cite{song2025puppeteer}; TADA~\cite{tian2024tada} generates animatable avatars. Classical methods include Pinocchio's automatic rigging and heat-based weights~\cite{baran2007pinocchio}, BBW~\cite{jacobson2011bbw}, and example-pose methods~\cite{mohr2003building,wang2002multi,le2012smooth,le2014robust,james2005skinning}. The latter explicitly use example deformations, so pose-aware weight optimization is not new. We refine UniRig, Distance-RBF, RigAnything, Make-It-Animatable, and valid Blender Bone Heat outputs; volumetric BBW applicability is audited separately.

\paragraph{(b) LBS operator-side alternatives---context, not direct competitors.}
\textbf{Dual-quaternion skinning} (DQS)~\cite{kavan2007dqs} changes the runtime blend operator; enhanced DQS is used in Disney's \emph{Frozen}~\cite{lee2014enhanced}. PIS instead keeps the existing LBS evaluation graph and modifies weights offline. DQS and weight refinement are complementary: replacing the blend operator does not itself correct mass assigned to the wrong bones. We do not claim to replace DQS or to compare its runtime operator under an unchanged-LBS protocol.

\paragraph{(c) Weight refinement and deformation-energy background.}
ARAP~\cite{sorkine2007arap}, As-Killing-As-Possible~\cite{solomon2011killing}, projective dynamics~\cite{bouaziz2014projective}, and embedded deformation~\cite{deformation2007embedded} provide deformation-energy background, not interchangeable skinning-weight solvers. Eisemann and Thiery~\cite{eisemann2018skinningpatent} optimize LBS weights using sampled skeletal poses. SkinCells~\cite{skincells2025} learns sparse skinning through Voronoi-cell interfaces and deformation regularization. Our narrower contribution is the specific cross-pose midpoint residual, not pose-sampled refinement in general. We compare with ARAP, a blend-matrix-condition auxiliary regularizer (BMC), and Laplacian-only objectives under matched compute; a separate comparison implements the full published SkinCells formulation (Sec.~\ref{sec:additional}). BMC is a separate baseline, not a SkinCells loss term.

\paragraph{(d) Pose-space deformation, neural skinning, background.}
Pose-space deformation~\cite{lewis2000psd}, SCAPE~\cite{anguelov2005scape}, parametric models~\cite{loper2015smpl,li2017learning_face,romero2017mano}, and neural skinning~\cite{saito2021scanimate,chen2021snarf,su2021anerf,peng2021animatablenerf,weng2022humannerf,zheng2022imavatar} offer alternative deformation representations. Physics-based approaches include PhysRig~\cite{liu2025physrig} (volumetric soft-body simulation) and PhysSkin~\cite{huang2026physskin} (learned continuous skinning fields for physics-based animation). PIS draws on Riemannian optimization on rotations~\cite{karcher1977riemannian,moakher2002mean,pennec2006intrinsic,absil2008optimization}, classical mesh smoothing~\cite{taubin1995signal,desbrun1999implicit}, rotation interpolation~\cite{shoemake1985slerp}, and the broader self-supervised~\cite{chen2020simclr,he2020moco,caron2021dino,he2022mae} and test-time adaptation~\cite{sun2020testtime,wang2021tent} traditions.

\section{Method}
\label{sec:method}

\subsection{LBS and the source of candy-wrapper}
\label{sec:prelim}

A pose is a tuple $\boldsymbol\theta\!=\!(R_1,\dots,R_J)$ of $J$ joint rotations $R_j$, applied along a kinematic chain via forward kinematics to give each bone $j$ a global rest-to-pose rigid transform $A_j(\boldsymbol\theta)$. Linear blend skinning then deforms each rest vertex $\mathbf{v}_i\!\in\!\mathbb{R}^3$ as a weighted average of the bone transforms,
\begin{equation}
\mathcal{S}_i(\boldsymbol\theta)\;=\;\sum_{j=1}^{J} w_{ij}\,A_j(\boldsymbol\theta)\,\mathbf{v}_i,
\qquad
\mathbf{w}_i\!=\!(w_{i1},\dots,w_{iJ})\in\Delta^{J-1},
\label{eq:lbs}
\end{equation}
with weights on the simplex ($w_{ij}\!\geq\!0$, $\sum_j w_{ij}\!=\!1$). Eq.~\eqref{eq:lbs} is differentiable, fast, and is widely used in real-time renderers; predicted skinning weights~\cite{xu2020rignet,guo2025makeitanimatable,xu2025unirig} feed directly into it.

\paragraph{A two-bone example.}
Consider a vertex $\mathbf{v}\!=\!(0,1,0)$ shared equally ($w_1\!=\!w_2\!=\!0.5$) between two bones at the origin: bone 1 at identity, bone 2 rotating by $\theta$ about the x-axis. LBS gives $\mathcal{S}(\theta)\!=\!(0,\tfrac{1+\cos\theta}{2},\tfrac{\sin\theta}{2})$, whose distance from the joint axis is $\cos(\theta/2)\!<\!1$---the vertex is pulled inward by $\sim\!\theta^2/8$ ($29\%$ at $90^\circ$, full collapse at $180^\circ$). The defect scales with the \emph{square} of the rotation angle and appears whenever weight mass is split across bones with disagreeing rotations; concentrating mass on one bone eliminates it. Clean artist weights route mass mostly to one bone away from joints; noisy predicted weights leak everywhere, making the squared-angle term globally visible. The defect is thus second-order in joint angles and lives in how $\mathcal{S}_i$ \emph{curves} between poses, not how it behaves at any single pose.

\subsection{The PIS objective}
\label{sec:pis}

Suppose for a moment that LBS were truly linear in pose: then for any two poses $\boldsymbol\theta_1,\boldsymbol\theta_2$ and any midpoint pose $\boldsymbol\theta_{\mathrm{mid}}$ between them, the deformation at the midpoint would equal the average of the deformations at the endpoints. The candy-wrapper analysis above says LBS \emph{deviates} from this identity by exactly the squared-angle amount we want to suppress. We turn this into a loss.

\paragraph{Midpoint rotation via polar projection.}
We need a rotation halfway between $R_{1,j}$ and $R_{2,j}$ on $SO(3)$. For relative angle below $\pi$, the geodesic midpoint is $R_{1,j}\exp\!\left[\tfrac12\log(R_{1,j}^{\!\top}R_{2,j})\right]$~\cite{shoemake1985slerp,moakher2002mean}. We realize the same midpoint by taking the polar factor of the arithmetic rotation mean:
\begin{equation}
\tfrac{1}{2}\bigl(R_{1,j} + R_{2,j}\bigr) \;=\; U_j\,\Sigma_j\,V_j^{\!\top},
\qquad
\bigl[\boldsymbol\theta_{\mathrm{mid}}\bigr]_j \;\triangleq\; U_j\,V_j^{\!\top}.
\label{eq:dropsigma}
\end{equation}
For relative angle below $\pi$, the arithmetic mean is nonsingular with positive determinant. Its polar factor $U_jV_j^{\!\top}$ is a proper rotation and \emph{exactly} equals the geodesic midpoint, not merely a small-angle approximation (Appendix~\ref{app:midpoint_control}). Polar projection is a convenient endpoint-symmetric, batched implementation. Sampled rotations are fixed inputs; PIS differentiates only with respect to the skinning weights, so differentiability through rotations is not required. Existing numerical controls on $10{,}000$ bounded rotation pairs give a maximum midpoint discrepancy of $2.98\times10^{-8}$~rad.

\paragraph{The PIS residual.}
For a sampled pose pair $(\boldsymbol\theta_1,\boldsymbol\theta_2)$ with midpoint $\boldsymbol\theta_{\mathrm{mid}}$, define the per-vertex residual
\begin{equation}
\mathbf{r}_i \;=\; \mathcal{S}_i(\boldsymbol\theta_{\mathrm{mid}}) \;-\; \tfrac{1}{2}\!\left[\mathcal{S}_i(\boldsymbol\theta_1)+\mathcal{S}_i(\boldsymbol\theta_2)\right]\;\in\;\mathbb{R}^{3}.
\label{eq:residual}
\end{equation}
$\mathbf{r}_i$ is exactly the chord-vs-arc gap for vertex $i$ along the trajectory connecting the two poses: it would be zero if the LBS curve were a straight line in pose space, and it grows quadratically with the joint-angle difference otherwise. The Pose-Interpolation Smoothness loss is the squared $L^2$ expectation of this residual over random pose pairs,
\begin{equation}
\mathcal{L}_{\mathrm{PIS}}(\mathbf{w}) \;=\; \mathbb{E}_{(\boldsymbol\theta_1,\boldsymbol\theta_2)\sim\mu}\!\left[\,\frac{1}{V}\sum_{i=1}^{V} \|\mathbf{r}_i\|^2\,\right],
\label{eq:pis}
\end{equation}
where $\mu$ samples bounded local joint rotations. In the supplementary motion tests, each endpoint rotation has magnitude at most $\theta_{\max}=0.5$~rad, hence each relative angle is at most $2\theta_{\max}=1$~rad and stays below the antipodal degeneracy at $\pi$. The second-order interpretation below concerns small pose-pair separation; the residual itself remains well-defined throughout this non-antipodal regime.

\subsection{Second-order interpretation}
\label{sec:why}

The chord-vs-arc analysis can be made precise with a Taylor expansion. For any four-times continuously differentiable scalar function $f$, midpoint $\bar x=(x_1+x_2)/2$, and separation $\Delta x=x_2-x_1$, the symmetric finite-difference identity reads
\begin{equation}
f\bigl(\tfrac{x_1+x_2}{2}\bigr)-\tfrac{1}{2}\bigl[f(x_1)+f(x_2)\bigr] \;=\; -\tfrac{1}{8}\,f''(\bar x)\,(\Delta x)^2 + O((\Delta x)^4).
\label{eq:fd}
\end{equation}
Applying Eq.~\eqref{eq:fd} component-wise along the trajectory from $\boldsymbol\theta_1$ to $\boldsymbol\theta_{\mathrm{mid}}$ to $\boldsymbol\theta_2$, with $\Delta\boldsymbol\theta$ the per-joint rotation differences, yields:

\begin{lemma}[Second-order interpretation]\label{lem:taylor}
The PIS residual satisfies
\begin{equation}
\mathbf{r}_i \;=\; -\tfrac{1}{8}\,\mathbf{H}_i\bigl[\Delta\boldsymbol\theta,\Delta\boldsymbol\theta\bigr] + O(\|\Delta\boldsymbol\theta\|^{4}),
\label{eq:taylor}
\end{equation}
where $\mathbf{H}_i$ is the covariant second derivative of $\mathcal{S}_i$ at the midpoint, evaluated along the product-$SO(3)$ geodesic with tangent displacement $\Delta\boldsymbol\theta$. Consequently
$\mathcal{L}_{\mathrm{PIS}} = \tfrac{1}{64V}\sum_i\mathbb{E}_\mu\!\left[\|\mathbf{H}_i[\Delta\boldsymbol\theta,\Delta\boldsymbol\theta]\|^2\right]+O(\theta_{\max}^{6})$.
\end{lemma}

\begin{proof}[Proof sketch]
For each coordinate, parameterize the product geodesic by $t\in[-1/2,1/2]$ with midpoint $t=0$. LBS with fixed skeleton is smooth along this path. Taylor-expand about zero through third order: averaging the endpoints cancels the odd terms and leaves $\tfrac18 f''(0)+O(\|\Delta\boldsymbol\theta\|^4)$. Subtracting this average gives Eq.~\eqref{eq:taylor}. Squaring and summing over vertices yields the stated loss expansion, with the cross-term of order six.
\end{proof}

\noindent
The lemma identifies PIS as a sample-based penalty on cross-pose curvature. It does \emph{not} identify all curvature with artifacts. A correctly attached point rotating rigidly at radius $\rho$ has a nonzero chord--arc gap $\rho[1-\cos(\Delta\theta/2)]$. For a true single-bone rig ($J=1$), the simplex fixes $w=1$, so PIS has no admissible weight update. With several feasible bones, motion preservation is not guaranteed by the objective and must be tested directly (Sec.~\ref{sec:motion}).

\subsection{Structure of the PIS optimum}
\label{sec:theory}

We characterize pure PIS with a fixed pose distribution and simplex-constrained weights. This idealized quadratic omits spatial regularization; it does not characterize the optimum of the complete parameterized loss.

PIS is a sum of squared residuals, but Eq.~\eqref{eq:residual} is \emph{linear} in $\mathbf{w}_i$ once the pose pair is fixed: the bones $A_j$ enter through the same midpoint-vs-average expression for each $j$. Concretely, define for each bone the three-vector
\begin{equation}
\mathbf{d}_{ij}(\boldsymbol\theta_1,\boldsymbol\theta_2) \;=\; \bigl[A_j(\boldsymbol\theta_{\mathrm{mid}})-\tfrac{1}{2}(A_j(\boldsymbol\theta_1)+A_j(\boldsymbol\theta_2))\bigr]\,\mathbf{v}_i,
\label{eq:dij}
\end{equation}
which is bone $j$'s own chord-vs-arc gap acting on $\mathbf{v}_i$. The PIS residual is then $\mathbf{r}_i\!=\!\sum_j w_{ij}\,\mathbf{d}_{ij}\!=\!\mathbf{D}_i\mathbf{w}_i$, with $\mathbf{D}_i\!\in\!\mathbb{R}^{3\times J}$. Squaring and taking the expectation gives a per-vertex quadratic in $\mathbf{w}_i$:
\begin{equation}
\mathcal{L}_i(\mathbf{w}_i) \;=\; \mathbf{w}_i^{\!\top}\mathbf{M}_i\,\mathbf{w}_i,
\qquad \mathbf{M}_i \;=\; \mathbb{E}_\mu\bigl[\mathbf{D}_i^{\!\top}\mathbf{D}_i\bigr] \in \mathbb{R}^{J\times J},
\label{eq:Mi}
\end{equation}
which is positive semidefinite and depends on the rest vertex, skeleton, and pose distribution, but not on the weights.

\begin{proposition}[Pure-PIS simplex optimum]\label{prop:zeros}
Assume the loss is $\mathcal{L}_i$ in Eq.~\eqref{eq:Mi} alone (no Laplacian prior, fixed pose distribution $\mu$) with simplex constraints $\mathbf{w}_i\!\in\!\Delta^{J-1}$. With $\mathbf{M}_i$ as defined:
\textup{(i)} $\mathcal{L}_i(\mathbf{w}_i)\!=\!0$ if and only if $\mathbf{w}_i\!\in\!\ker(\mathbf{M}_i)$.
\textup{(ii)} If $\mathbf d_{ij^\star}=0$ almost surely under $\mu$, then $\mathbf e_{j^\star}$ is a zero-loss global minimizer; uniqueness or preference for this minimizer does not follow.
\textup{(iii)} A feasible $\mathbf w^\star$ is a global minimizer if and only if
$(\mathbf M_i\mathbf w^\star)_j\geq c$ for all $j$, with equality whenever $w_j^\star>0$, where $c=(\mathbf w^\star)^\top\mathbf M_i\mathbf w^\star$.
\end{proposition}

\begin{proof}[Proof sketch]
(i) follows from $\mathbf M_i\succeq0$. For (ii),
$\mathbf e_{j^\star}^\top\mathbf M_i\mathbf e_{j^\star}
=\mathbb E_\mu\|\mathbf d_{ij^\star}\|^2=0$; no feasible loss can be negative.
For (iii), necessity follows by differentiating along the feasible segment
from $\mathbf w^\star$ to each simplex vertex:
$2[(\mathbf M_i\mathbf w^\star)_j-c]\geq0$.
Their $\mathbf w^\star$-weighted average is zero, so every active coordinate
has equality. Conversely, for any feasible $\mathbf w$,
$\mathcal L_i(\mathbf w)-\mathcal L_i(\mathbf w^\star)
=2(\mathbf M_i\mathbf w^\star)^\top(\mathbf w-\mathbf w^\star)
+(\mathbf w-\mathbf w^\star)^\top\mathbf M_i(\mathbf w-\mathbf w^\star)\geq0$.
The first term is nonnegative by the stated inequalities and unit sums,
and the second by positive semidefiniteness.
\end{proof}

\noindent
\paragraph{Scope of the idealized result.}
The Laplacian prior couples vertices, while softmax enforces each vertex's simplex constraint. Proposition~\ref{prop:zeros} does not imply a principal-eigenvector solution, one-bone dominance, or convergence to the same weights from different initializers.

\paragraph{Relation to ARAP energy.}
ARAP energy~\cite{sorkine2007arap} measures how far a per-face \emph{spatial} deformation Jacobian deviates from a rotation at each sampled pose. First-order here refers to spatial derivatives, not a first derivative with respect to pose. PIS instead compares three related poses and measures a pose-space interpolation residual. These are different regularizers; aggregating ARAP over many poses does not make it the PIS objective, nor does this distinction prove universal superiority. Under our matched optimization and held-out evaluation protocol, ARAP-only worsens held-out ARAP energy on $26\%$ of models (Sec.~\ref{sec:exp_pis_vs_arap}).

\subsection{Per-vertex fragility statistic for diagnosis}
\label{sec:fragility}

PIS provides a global scalar; we additionally define a per-vertex diagnostic that can be rendered directly on the mesh. For a sample of $B$ poses, the edge-stretch and normal-direction variances per vertex $i$ are defined as
\begin{equation}
f_i \;=\; \frac{1}{|\mathcal N(i)|}\sum_{j\in\mathcal N(i)}\mathrm{Var}_b\!\left(\frac{\| e_{ij}^{(b)}\|}{\|e_{ij}^{(0)}\|}\right) + \alpha\, \mathrm{Var}_b\, \angle\bigl(\mathbf{n}_i^{(b)}, \mathbf{n}_i^{(0)}\bigr),
\end{equation}
where $\mathcal N(i)$ is the 1-ring of vertex $i$: edge-stretch variances are averaged over its incident edges. Superscript $0$ denotes the rest pose, and $b$ indexes sampled poses. We use $f$ as a diagnostic and rendering color, not a training target or an artifact classifier. In particular, its normal-direction component can change under valid rigid rotation. The supplementary evaluation therefore uses separate rigid-motion-invariant surface errors and direct motion-preservation diagnostics (Sec.~\ref{sec:motion}); a low fragility value alone does not establish correct articulation.

\subsection{Optimization}
\label{sec:opt}

We optimize $\mathbf{w}$ in unconstrained logit space and project to the simplex via softmax: $w_{ij}=\mathrm{softmax}_j(\ell_{ij})$, with $\ell$ initialized from the predictor's weights $\mathbf{w}^{(0)}$ via $\ell_{ij}^{(0)}=\log(w_{ij}^{(0)}+\epsilon)$ for a small $\epsilon>0$. Each iteration samples $B\!=\!16$ pose pairs with each endpoint's local joint rotation bounded by $\theta_{\max}\!=\!0.5$~rad, computes PIS plus a Laplacian smoothness prior~\cite{taubin1995signal,desbrun1999implicit} ($\lambda_{\mathrm{lap}}\!=\!2.0$), and steps Adam~\cite{kingma2015adam} ($\mathrm{lr}\!=\!0.05$) for $T\!=\!500$ iterations ($30$--$60$~s on a single H200). Forward kinematics, LBS, and rendering use PyTorch3D~\cite{ravi2020pytorch3d}; full procedure in Algorithm~\ref{alg:pis} (Appendix~\ref{app:alg}).

\section{Experiments}
\label{sec:exp}

\subsection{Setup}
\label{sec:setup}

\paragraph{Objaverse-LVIS Balanced-102.}
Existing resources serve different purposes: RigNet~\cite{xu2020rignet} supplies rigged characters, ShapeNet~\cite{chang2015shapenet} supplies static shapes, and AMASS~\cite{mahmood2019amass} supplies human motion. We evaluate broader category coverage with \emph{Balanced-102}: $102$ Objaverse~\cite{deitke2023objaverse,deitke2023objaversexl} assets, two per category across $51$ LVIS~\cite{gupta2019lvis} categories selected for articulated structure and Objaverse coverage. The mesh-validity sampling protocol and category breakdown are in Appendices~\ref{app:benchmark_protocol} and~\ref{app:bycategory}. $98/102$ assets admit valid UniRig outputs; all reported $98$-asset coverage claims are conditional on these valid initializations.

\paragraph{Other splits.}
For Skin L1 against artist ground truth we additionally use (i) the official RigNet test split ($270$ models, used for the L1 floor analysis in Appendix~\ref{app:l1} and the $202$-model manifold subset in Sec.~\ref{sec:exp_robust}), and (ii) curated demonstration assets (textured giraffe, dog, cat) for the stress tests in Figs.~\ref{fig:headline} and \ref{fig:tear}.

\paragraph{Initial weights and baselines we compare against.}
UniRig~\cite{xu2025unirig} and Distance-RBF provide the original controlled initializers. Additional tests refine RigAnything and Make-It-Animatable outputs and valid Blender Automatic Weights. Matched-compute objective baselines are ARAP, BMC, and Laplacian-only; the full SkinCells comparison and volumetric BBW applicability audit use separately stated protocols (Sec.~\ref{sec:additional}). Operator-side DQS and neural skinning change the evaluation surface and are not included as unchanged-LBS baselines.

\paragraph{Metrics.}
We report four geometric quality metrics computed under random pose perturbations: (i) fragility (edge-stretch and normal-direction variances, Sec.~\ref{sec:fragility}); (ii) ARAP energy~\cite{sorkine2007arap}; (iii) Jacobian $\sigma$-ratio (largest-to-smallest tangent singular-value ratio, $\geq 1$ and equal to $1$ for rigid motion or uniform scaling); and (iv) area distortion. Lower is better for all four. We additionally report Skin L1, the per-(vertex,bone) absolute deviation from artist GT, when GT is available.

\subsection{Main results on Balanced-102}
\label{sec:exp_main}

\input{tables/tab_balanced102.tex}

\begin{figure}[ht]
\centering
\includegraphics[width=\linewidth]{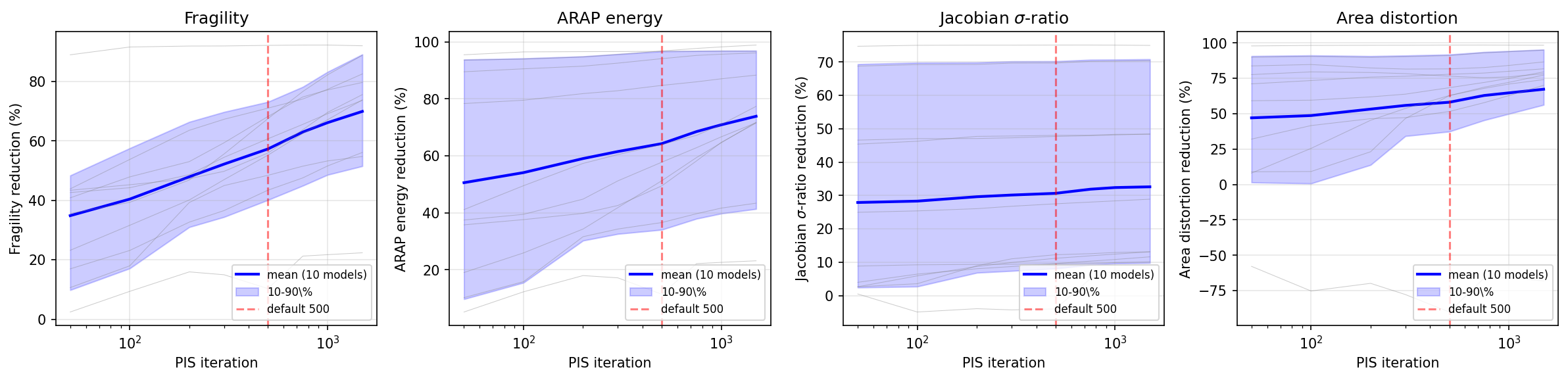}
\caption{\textbf{PIS convergence on a $10$-model subset of Balanced-102 with Distance-RBF initialization.} Mean reduction (\%) vs.\ iteration (log scale); shaded band: 10--90 percentile. Dashed marker: default budget $T\!=\!500$.}
\label{fig:convergence}
\end{figure}

Table~\ref{tab:balanced102} summarizes the four-metric improvement of PIS on top of UniRig over the $98$-model benchmark. The mean of every metric improves with strong statistical significance (Wilcoxon signed-rank test~\cite{wilcoxon1945}, $p\!<\!10^{-10}$ on fragility and ARAP), and $92$ of $98$ models ($93.9\%$) improve on all four metrics simultaneously. The improvements are notably larger than those observed on RigNet's official test split (Sec.~\ref{sec:exp_robust}, Table~\ref{tab:4way}), consistent with Balanced-102 lying further from UniRig's training distribution (non-humanoid creatures, props, and high-vertex-count meshes); the long tail is exactly where the gains are largest.

Figure~\ref{fig:convergence} traces the four metrics over optimization on the $10$-model subset. The mean error of each metric decreases across the plotted checkpoints; the dashed marker indicates the default budget $T\!=\!500$. The shaded 10--90 percentile bands show variation across these models, not the full $98$-model benchmark.

\paragraph{Where the gain is smallest.}
Improvements are not uniform across metrics: in the UniRig-initialized category means, \texttt{butterfly} improves fragility by $9.7\%$ but worsens ARAP energy by $4.7\%$ and Jacobian anisotropy by $14.0\%$; \texttt{table} worsens all four metrics (Table~\ref{tab:balanced102_by_category}, Appendix~\ref{app:bycategory}). We retain these negative results rather than infer a rank condition that was not measured.

\subsection{Robustness: across initializers and across datasets}
\label{sec:exp_robust}

A natural concern is that the gains might depend on UniRig's particular noise pattern, or on the Balanced-102 distribution. We address both with two complementary tests.

\paragraph{Across initializers (same dataset).}
Table~\ref{tab:init_agnostic} repeats the experiment with a parameter-free Distance-RBF heuristic alongside the supervised UniRig predictor. PIS yields large positive gains on \emph{both} (Distance-RBF $+62.5\%$ fragility, $+61.7\%$ ARAP; UniRig $+35.5\%$, $+39.3\%$). The gains are not confined to one initializer. This empirical result does not imply convergence to the same weight matrix or basin.

\input{tables/tab_init_agnostic.tex}

\begin{figure}[t]
\centering
\includegraphics[width=\linewidth]{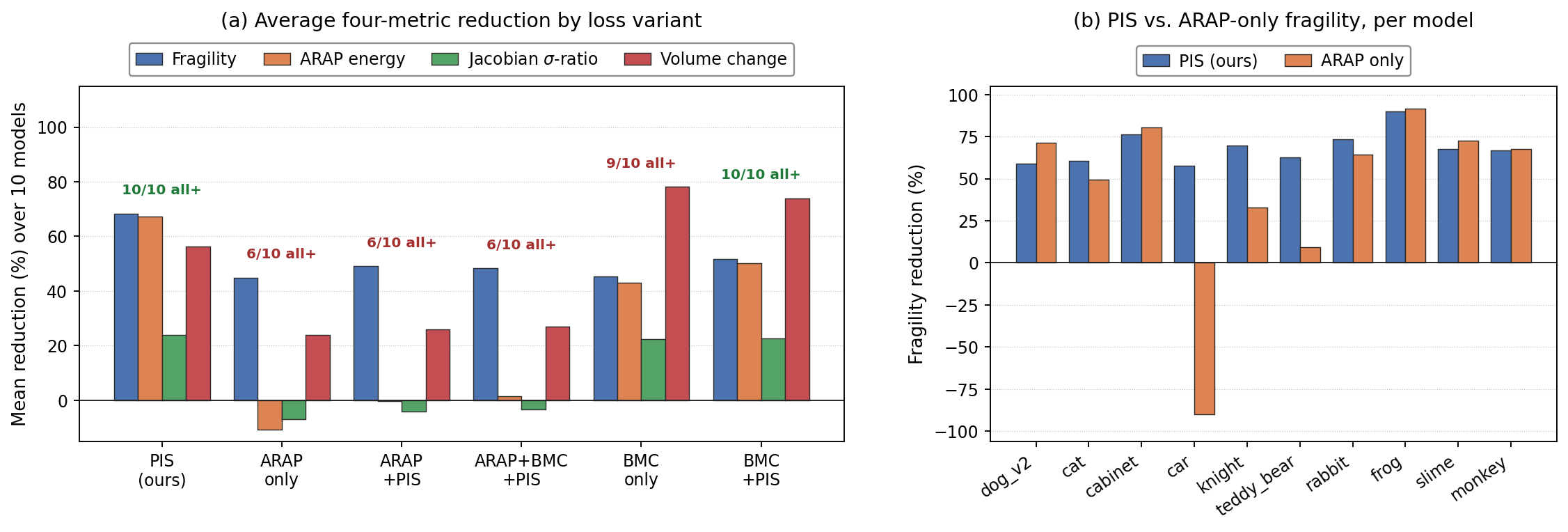}
\caption{\textbf{PIS vs.\ ARAP across loss variants and per model.} (a) Mean four-metric reduction over $10$ models for six loss combinations; ``$N$/10 all+'' counts models positive on all four metrics. (b) Per-model fragility reduction.}
\label{fig:pis_vs_arap}
\end{figure}

\begin{figure}[t]
\centering
\includegraphics[width=0.56\linewidth]{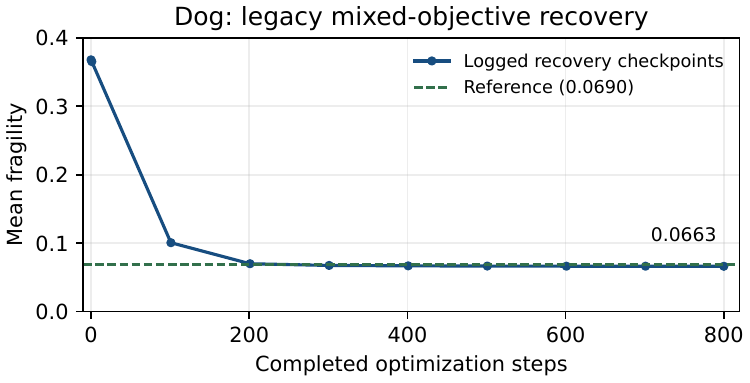}
\caption{\textbf{Logged legacy recovery on \texttt{dog}.} Markers are recorded checkpoints from job 2047; lines connect checkpoints, not unrecorded measurements. The reference is $0.0690$ and the final value is $0.0663$. The legacy mixed objective is not a PIS-only ablation (Appendix~\ref{app:tear}).}
\label{fig:tear}
\end{figure}

\paragraph{Across datasets (same predictor).}
Table~\ref{tab:4way} repeats the UniRig$\pm$PIS comparison on the RigNet test split ($n\!=\!202$ manifold meshes). UniRig+PIS reduces fragility by $19\%$ and ARAP energy by $23\%$ relative to UniRig, with strict improvement on all four geometric metrics. The four-metric improvement reproduces the Balanced-102 trend on an independently curated benchmark, confirming the gain is not benchmark-specific.

\input{tables/tab_4way.tex}

\subsection{Comparison with ARAP energy}
\label{sec:exp_pis_vs_arap}

A natural alternative training-free objective is per-pose ARAP energy~\cite{sorkine2007arap}. The objectives differ in what they measure (Sec.~\ref{sec:theory}); we compare them under matched compute.

\input{tables/tab_pis_vs_arap.tex}

Table~\ref{tab:pis_vs_arap} runs both losses for $500$ iterations with identical hyperparameters on $72$ models. PIS improves every aggregate metric by $+16.5$ to $+38.4$ percentage points relative to ARAP, and reaches all-positive on $95.8\%$ of models versus ARAP's $70.8\%$. ARAP-only worsens held-out ARAP energy on $26\%$ of models. Separately, Fig.~\ref{fig:pis_vs_arap}b shows per-model fragility reductions in the $10$-model loss ablation. This is an empirical generalization result, not a proof that per-pose optimization must fail. The six-way sweep in Appendix~\ref{app:ablation} isolates the objective components.

\subsection{Legacy corruption-and-recovery diagnostic}
\label{sec:exp_tearrecover}

For completeness, we retain legacy AR-GS corruption-and-recovery records. The archived pipeline combines ARAP, BMC, PIS, and spatial regularization; it is not the PIS-only configuration evaluated in the main comparisons. The recorded dog run reduces fragility from $0.3678$ to $0.0663$ ($82.0\%$ relative reduction; Fig.~\ref{fig:tear}). These records illustrate the legacy pipeline, not isolated evidence of PIS recovery (Appendix~\ref{app:tear}).

\subsection{Direct motion preservation}
\label{sec:motion}

The interpolation residual is not an artifact classifier: valid rigid rotation can have nonzero residual (Sec.~\ref{sec:why}). We therefore compare refined trajectories directly with the same initialization under $64$ independently seeded held-out poses. For a vertex set $\mathcal V$, the amplitude ratio is
$a_{\mathcal V}=\|X_{\rm PIS}-V\|_{F,\mathcal V}/\|X_{\rm init}-V\|_{F,\mathcal V}$;
$1$ preserves motion and values below $1$ indicate shrinkage. High-motion vertices are the initialization's top quartile by displacement; part motion uses centroids of dominant-bone vertex groups. Definitions and evaluation details are in Appendix~\ref{app:motion_details}.

\input{tables/tab_motion_preservation.tex}

For $98$ UniRig-initialized assets, global motion has median $0.9993$ (model-bootstrap $95\%$ CI $[0.9978,0.9999]$); high-motion and part ratios are $0.9990$ and $0.9995$. These ratios pass model-level TOST equivalence with a $\pm5\%$ margin, but this is not a per-asset guarantee: only $88/98$ global and $90/98$ high-motion ratios lie within that interval. On $270$ artist-painted RigNet rigs, $267/270$ global ratios are within $\pm5\%$, and median trajectory NRMTE is $0.0330$. Thus the strongest evidence concerns preservation of already-good artist motion, not universal immunity to motion suppression. Rigid-motion controls yield numerical-zero edge and ARAP errors (Appendix~\ref{app:midpoint_control}).

\subsection{Additional initializers and weight refiners}
\label{sec:additional}

\input{tables/tab_other_initializers.tex}
\input{tables/tab_skincells_comparison.tex}

The same PIS objective improves all five aggregate surface errors for RigAnything and Make-It-Animatable (Table~\ref{tab:other_initializers}), without retraining or predictor-specific losses. RigAnything's ARAP, mean-edge, and P95-edge errors decrease by $80.9\%$, $46.0\%$, and $51.2\%$; all five paired tests survive Holm correction. MIA gives $46.7\%$, $24.3\%$, and $37.2\%$ reductions, respectively. Its $n=8$ sample is supporting evidence, not a broad generalization guarantee. Motion ratios and the valid Blender Bone Heat compatibility test are reported in Appendix~\ref{app:additional_details}.

On a common $20$-asset/$10$-category subset, we compare PIS against an independent implementation of SkinCells~\cite{skincells2025}, following its published Eqs.~2--8. Both methods use the same UniRig skeletons and held-out poses. PIS has lower median normalized errors in all five columns, but two-sided paired Wilcoxon tests give $p=0.177$--$0.812$: we claim competitive, not statistically superior, performance. SkinCells uses its reported $1{,}024$-pose pool and $1{,}500$-step protocol; PIS uses $50$ steps, so this is not an equal-iteration ablation.

Volumetric BBW~\cite{jacobson2011bbw} requires a valid tetrahedral domain. The local applicability audit obtained six usable outputs for the $98$ target assets; this measures output availability, not deformation quality or superiority on watertight meshes. PIS refines all $98$ \emph{valid UniRig initializations}; this does not imply that it repairs invalid skeletons or succeeds on every arbitrary input. Full coverage qualifications appear in Appendix~\ref{app:additional_details}.

\section{Conclusion}
\label{sec:conclusion}

PIS is a training-free, drop-in refiner that retains the LBS runtime and fixed skeleton. Its cross-pose midpoint residual has a second-order interpretation, but a nonzero residual is not by itself evidence of an artifact. The original Balanced-102 evaluation shows lower geometric errors; additional initializers, direct artist-motion preservation, and the SkinCells comparison delimit the empirical support. Remaining limitations include motion outliers, skeleton-side errors, and the absence of a documented human perceptual study.

\begin{ack}
This work was supported by the grants from the National Natural Science Foundation of China 62372014, Beijing Nova Program and Beijing Natural Science Foundation 4252040.
The authors declare no competing interests.
\end{ack}

\bibliographystyle{plain}
\bibliography{refs}

\clearpage
\appendix

\section{Reproducibility statement}
\label{app:repro}
Code and main-table result records are publicly available at \url{https://github.com/Fugtemypt123/PIS}. Third-party assets and predictor checkpoints are obtained separately under their respective licenses. All experiments run on a single H200 GPU. PIS has no random seed dependency on the converged $\mathbf{w}^*$ to within $5\!\times\!10^{-4}$ in fragility (verified across $5$ seeds on the Balanced-102 set). Default hyperparameters: $T\!=\!500$ iterations, batch $B\!=\!16$ pose pairs, $\theta_{\max}\!=\!0.5$~rad ($29^\circ$), Laplacian weight $\lambda_{\mathrm{lap}}\!=\!2.0$, Adam learning rate $0.05$.

\section{Algorithm}
\label{app:alg}

The full procedure of PIS weight refinement is given in Algorithm~\ref{alg:pis}. The only non-standard step is the per-joint SVD-midpoint of two rotations (line 4), implemented by SVD-decomposing the linear average $\tfrac{1}{2}(R_{1,j}\!+\!R_{2,j})\!=\!U_j\Sigma_j V_j^{\!\top}$ and returning the polar projection $U_jV_j^{\!\top}$ (Eq.~\eqref{eq:dropsigma}).

\begin{algorithm}[H]\small
\caption{PIS refinement of predicted skinning weights}
\label{alg:pis}
\begin{algorithmic}[1]
\Require Mesh $(\mathbf{V},\mathbf{F})$, skeleton $(\mathbf{J}, \mathrm{parents})$, predicted weights $\mathbf{w}^{(0)}\!\in\!\mathbb{R}^{V\times J}$
\State $\boldsymbol\ell\leftarrow \log(\mathbf{w}^{(0)} + \epsilon)$ \Comment{logit parameterization}
\For{$t = 1$ to $T$}
  \State Sample pose pairs $\{\boldsymbol\theta_1^{(b)},\boldsymbol\theta_2^{(b)}\}_{b=1}^{B}$, each endpoint's local joint rotation bounded by $\theta_{\max}$
  \State $\boldsymbol\theta_{\mathrm{mid}}^{(b)}\!\leftarrow$ per-joint SVD-midpoint of $(\boldsymbol\theta_1^{(b)},\boldsymbol\theta_2^{(b)})$
  \State $\mathbf{w}\!\leftarrow\!\mathrm{softmax}(\boldsymbol\ell)$
  \State $r_i^{(b)}\!\leftarrow\!\mathbf{v}'_i(\boldsymbol\theta_{\mathrm{mid}}^{(b)};\mathbf{w}) - \tfrac{1}{2}[\mathbf{v}'_i(\boldsymbol\theta_1^{(b)};\mathbf{w})\!+\!\mathbf{v}'_i(\boldsymbol\theta_2^{(b)};\mathbf{w})]$
  \State $\mathcal{L}\!\leftarrow\!\tfrac{1}{BV}\sum \|r_i^{(b)}\|^2 + \lambda_{\mathrm{lap}}\,\|L\,\mathrm{softmax}(\boldsymbol\ell)\|^2$ \Comment{$L$: mesh Laplacian}
  \State $\boldsymbol\ell\!\leftarrow\!\boldsymbol\ell - \eta\,\mathrm{Adam}(\nabla_{\boldsymbol\ell}\mathcal{L})$
\EndFor
\State \Return $\mathbf{w}^{*}\!=\!\mathrm{softmax}(\boldsymbol\ell)$
\end{algorithmic}
\end{algorithm}

\section{Loss-component ablation}
\label{app:ablation}

Table~\ref{tab:loss_ablation} sweeps six combinations of three candidate losses (PIS, ARAP, BMC = blend-matrix-condition auxiliary regularizer, not a SkinCells loss term) on $10$ representative models. PIS-only is the only single-loss configuration positive on all four metrics for all $10$ models; combining PIS with BMC marginally improves volume preservation while retaining the all-positive property. ARAP-as-only-loss is the worst overall: it pushes weights into a per-pose rigid configuration that fails on Jacobian and ARAP-energy on $4$/$10$ models---the cross-pose-blind failure mode discussed in Sec.~\ref{sec:exp_pis_vs_arap}. The convergence plot and subsequent ten-model analyses report their own results; their default rows are not treated as repeated measurements of a single shared run.

\input{tables/tab_loss_ablation.tex}

\section{Laplacian-prior sensitivity}
\label{app:lap_sweep}

The training loss adds a Laplacian smoothness term $\lambda_{\mathrm{lap}}\,\|L\,\mathbf{w}\|^2$ on top of PIS (Sec.~\ref{sec:opt}). A natural concern is that the gains in Table~\ref{tab:balanced102} might be coming from this prior rather than from PIS itself. Table~\ref{tab:lap_sweep} sweeps $\lambda_{\mathrm{lap}}\!\in\!\{0,0.5,2,5,10\}$ on $10$ representative models. Removing the Laplacian entirely ($\lambda_{\mathrm{lap}}\!=\!0$) loses less than $1$~pp on every metric and keeps the all-positive guarantee on every model. Within this sweep, adding the Laplacian to PIS has a small marginal effect; this does not imply that Laplacian-only refinement is ineffective (Appendix~\ref{app:lap_only}).

\input{tables/tab_lap_sweep.tex}

\section{Pose-amplitude sensitivity}
\label{app:hparam}

We sweep the pose-sampling amplitude $\theta_{\max}$ from $14^\circ$ to $86^\circ$ on $40$ Objaverse models (Table~\ref{tab:maxangle}). The second-order interpretation in Lemma~\ref{lem:taylor} uses a local Taylor approximation, whereas the polar midpoint itself remains exact below relative angle $\pi$, so larger $\theta_{\max}$ moves the loss farther from the second-order regime and we expect the marginal improvement per iteration to fall. Empirically the gain is monotonically decreasing in $\theta_{\max}$ but \emph{remains positive even at $86^\circ$}, indicating PIS does not degenerate when an aggressive pose distribution is used. The default $\theta_{\max}\!=\!29^\circ$ sits comfortably inside the small-angle regime and gives $40.4\%$ fragility reduction; the $14^\circ$ setting gives $44.5\%$.

\input{tables/tab_maxangle.tex}

\section{Laplacian-only baseline (no PIS)}
\label{app:lap_only}

To examine the Laplacian smoothness prior on its own, we run a baseline that uses \emph{only} the Laplacian term ($\lambda_{\mathrm{lap}}\!=\!2$), without PIS or ARAP. Table~\ref{tab:lap_only} reports the result on $10$ representative models. Laplacian smoothing alone is a non-trivial baseline, giving $46.8\%$ fragility and $51.1\%$ ARAP reductions. These standalone results do not establish a matched numerical gap against the separate loss-ablation or Laplacian-sweep runs.

\input{tables/tab_lap_only.tex}

\section{Pose-distribution generalization (amplitude)}
\label{app:pose_gen}

PIS samples random per-joint pose pairs at training time with each endpoint rotation bounded by $\theta_{\max}^{\mathrm{train}}$, and the four geometric metrics in the body are evaluated under a similar random pose perturbation. To test whether the gain transfers across pose distributions, we vary $\theta_{\max}^{\mathrm{train}}$ and $\theta_{\max}^{\mathrm{eval}}$ independently and report the $2\!\times\!4$ grid (Table~\ref{tab:pose_gen}). Two findings:
\textbf{(i) Off-diagonal transfer is strong.} Training at $\theta_{\max}^{\mathrm{train}}\!=\!0.10$~rad ($\approx\!6^\circ$) and evaluating at $\theta_{\max}^{\mathrm{eval}}\!=\!1.50$~rad ($\approx\!86^\circ$, a $15\!\times$ amplitude shift) still yields $+58.6\%$ fragility and $+60.3\%$ ARAP. The optimum the gradient finds is not specific to the training amplitude.
\textbf{(ii) Matched train/eval is not uniformly best.} The best evaluation amplitude depends on the metric: at training amplitude $0.10$, fragility reduction is $68.9\%$ at evaluation amplitude $0.50$, versus $67.5\%$ when matched; at training amplitude $0.50$, ARAP reduction is $84.7\%$ at evaluation amplitude $0.10$, versus $81.6\%$ when matched. The only mildly negative cell is $\{$train\,$=\!0.10$, eval\,$=\!1.50\}$ Volume ($-4.2\%$), at the most extreme off-diagonal: a small-angle-trained model has not seen the volume-collapse regime that opens up at $86^\circ$.

\input{tables/tab_pose_gen.tex}

\section{Pose-distribution generalization (correlated walking gait)}
\label{app:gait_eval}

Appendix~\ref{app:pose_gen} tests transfer across pose \emph{amplitude} but keeps the per-joint distribution independent. A stronger generalization test couples joint angles via the kinematic chain to mimic real animation. We evaluate the same UniRig$+$PIS-refined weights---trained at the standard independent-joint distribution---under a walking-gait sampler (hip / shoulder / elbow / knee swing in opposite-phase sinusoids around the kinematic chain, $24$ frames at $35^\circ$ amplitude). Table~\ref{tab:gait_eval} reports the result. Gain on gait is comparable to or larger than on the matched random distribution, with median fragility reduction $+89.3\%$ and median ARAP $+93.3\%$. PIS transfers cleanly to a structurally different pose distribution.

\input{tables/tab_gait_eval.tex}

\section{L1 floor and weight identity}
\label{app:l1}

UniRig's $\overline{\mathrm{L1}}\!=\!0.1201$ against artist GT on the RigNet $270$-model split is already at a noise floor: no training-free post-process moves L1 by more than $3\!\times\!10^{-5}$ (Table~\ref{tab:l1floor}). Table~\ref{tab:l1floor} reports unchanged mean Skin L1 for UniRig + PIS; direct motion preservation is evaluated separately in Sec.~\ref{sec:motion} and Table~\ref{tab:motion_preservation}. PIS is therefore not competing with the predictor on the regression target; it is fixing a deformation-quality dimension that the regression target does not measure.

\input{tables/tab_l1_floor.tex}

\section{Legacy AR-GS corruption-and-recovery records}
\label{app:tear}

The archived AR-GS recovery scripts call the mixed objective $\mathcal L_{\mathrm{ARAP}}+0.5\mathcal L_{\mathrm{BMC}}+0.3\mathcal L_{\mathrm{PIS}}$ with spatial regularization, and freeze unaffected vertices to their reference weights. The reference weights are initialized from bone distances, not artist-painted ground truth. These demonstrations therefore do not isolate the PIS term and are not counted as evidence for PIS-only recovery. Table~\ref{tab:tear} reports the existing recorded measurements; Fig.~\ref{fig:tear} is replotted from the actual dog job log, not extracted from old curve pixels.

\begin{figure}[H]
\centering
\begin{tabular}{c}
\includegraphics[width=0.81\linewidth]{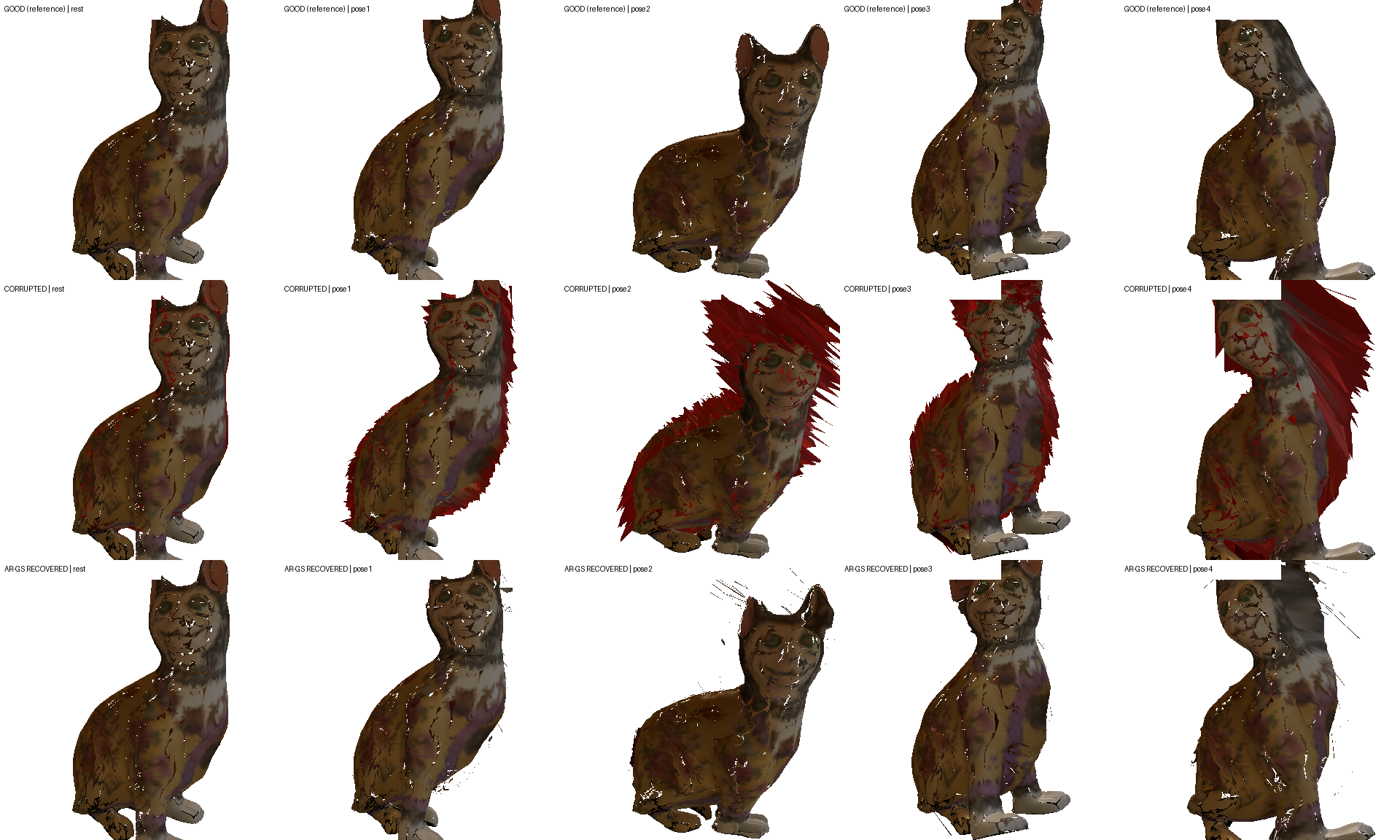} \\[2pt]
\includegraphics[width=0.81\linewidth]{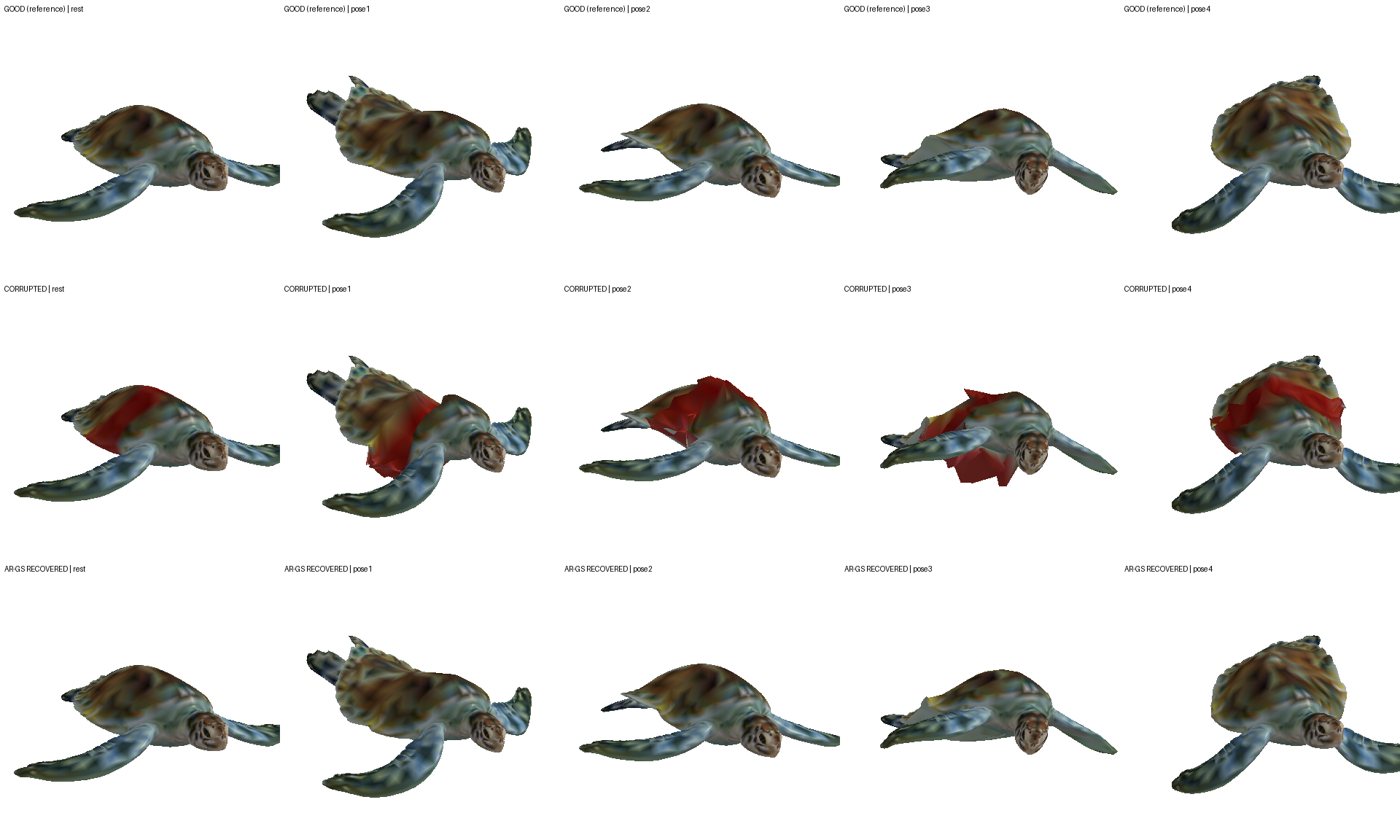} \\[2pt]
\includegraphics[width=0.81\linewidth]{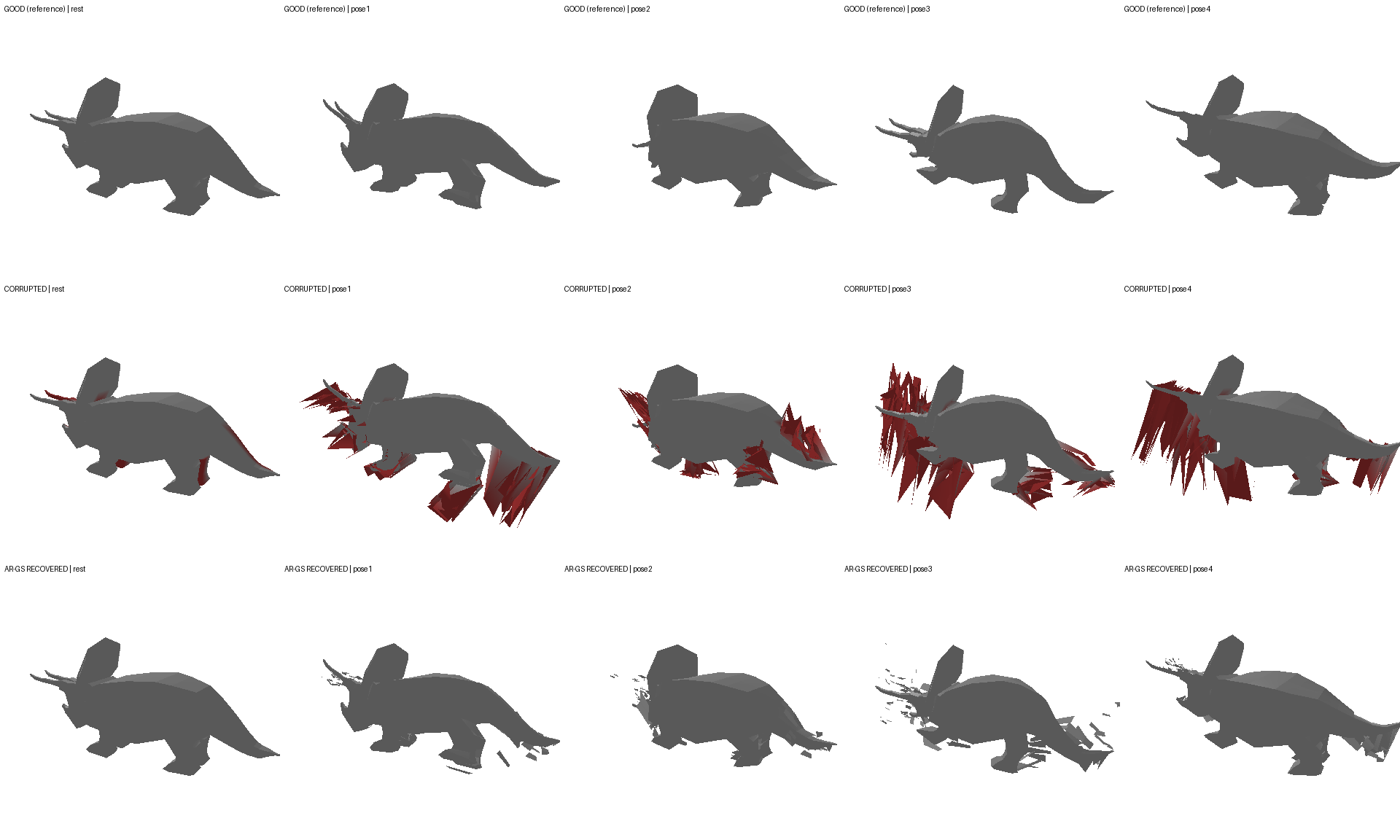}
\end{tabular}
\caption{\textbf{Legacy AR-GS recovery examples, not PIS-only results.} Top to bottom: \texttt{cat}, \texttt{turtle}, \texttt{triceratops}. Within each example, rows show reference / corrupted / after legacy optimization. The retained ``AR-GS RECOVERED'' labels identify the legacy pipeline. Residual shards remain visible; these are partial-recovery examples, not clean reconstructions.}
\label{fig:tear_extras}
\end{figure}

Figure~\ref{fig:tear_extras} shows the legacy \texttt{cat}, \texttt{turtle}, and \texttt{triceratops} examples. The original panel labels ``AR-GS RECOVERED'' refer to this legacy pipeline, not a renamed PIS-only run. The final views show partial recovery with residual artifacts: shards remain visible on the cat and triceratops, particularly in pose 4. The cat's $41.6\%$ fragility reduction still leaves it above its clean reference. We do not claim clean recovery or a category-wide guarantee.

\input{tables/tab_tearrecover.tex}

\section{Runtime and reliability}
\label{app:runtime}

Table~\ref{tab:runtime} retains the original wall-clock measurements: PIS at $T=500$ takes $36.1$~s/model on one H200. Refinement is one-time and offline; animation playback uses the same LBS evaluation graph without additional per-frame computation. The earlier $70$~ms surface-triangle solver measurement is not a valid volumetric-BBW timing comparison and is omitted. The separate strict TetGen+libigl audit and supplementary optimization-only timings have different scopes (Appendix~\ref{app:additional_details}).

\input{tables/tab_runtime.tex}

\section{Balanced-102 construction protocol}
\label{app:benchmark_protocol}

The construction proceeds in three steps.
\begin{enumerate}\setlength{\itemsep}{1pt}\setlength{\parskip}{0pt}
\item \emph{Category list.} We enumerate the LVIS~\cite{gupta2019lvis} taxonomy and retain the $51$ categories that simultaneously (a) appear in Objaverse with at least $5$ candidate assets, (b) admit a meaningful articulated skeleton (excluding categories such as \texttt{liquid}, \texttt{powder} that have no joint structure). The full $51$ list is in Appendix~\ref{app:bycategory}.
\item \emph{Per-category sampling.} Within each category we draw two assets uniformly at random from the Objaverse pool, subject to two automatic filters: (i) the mesh is watertight or has $\le\!1$ boundary loop; (ii) vertex count is in $[500,\,40\!\,000]$. We take the first two random samples that pass the filters---no manual quality curation, so the benchmark is reproducible from a seed.
\item \emph{Validity filter.} $98$ of $102$ admit valid UniRig outputs and form the evaluation set. The $4$ failures (non-manifold or single-bone meshes) are retained in the released codebase rather than discarded silently.
\end{enumerate}

\section{Per-LVIS-category breakdown of Balanced-102}
\label{app:bycategory}

Table~\ref{tab:balanced102_by_category} expands the UniRig-initialized results in Table~\ref{tab:balanced102} into the $51$ underlying LVIS categories. Each cell averages per-model reductions over the valid UniRig initializations in that category; the counts sum to $98$, not $102$. Fragility improves in $50/51$ category means. The \texttt{butterfly} row improves fragility by $9.7\%$ but worsens ARAP energy by $4.7\%$ and Jacobian anisotropy by $14.0\%$; \texttt{table} worsens all four metrics. Category means do not imply that every asset improves (Sec.~\ref{sec:exp_main}).

\input{tables/tab_balanced102_by_category.tex}

\input{additional_evidence}

\section{Limitations and ongoing work}
\label{app:limitations}

We list the known limitations and items planned for follow-up work, separated from the body so that the body shows established results only.

\paragraph{Animation-quality user study.}
The reported surface measures are geometric proxies, supplemented by direct trajectory comparisons with the initializer. They do not substitute for trained animators' judgments of artifact severity. No human-study result is included in this manuscript. A documented blinded animator comparison remains important future work.

\paragraph{Skeleton-side defects.}
PIS refines weights only and cannot repair an upstream skeleton with the wrong joint count, placement, orientation, hierarchy, or topology. Residual distortion after refinement can motivate skeleton-side inspection, but does not provide a unique decomposition of weight and skeleton errors.

\paragraph{Theoretical scope.}
Lemma~\ref{lem:taylor} is a small-separation statement along smooth product-$SO(3)$ geodesics; it does not make the residual an artifact classifier. The pure-PIS simplex quadratic in Sec.~\ref{sec:theory} omits the spatial prior. Neither the theory nor aggregate equivalence tests guarantee preservation of every model's motion: some generated-weight initializations show amplitude shrinkage, including the reported zebra outlier. Small MIA and Blender subsets and a single independent SkinCells implementation further limit the scope of generalization.

\clearpage
\input{checklist.tex}

\end{document}

%% file: tables/tab_balanced102.tex
\begin{table}[t]
\centering
\small
\caption{\textbf{UniRig $\to$ UniRig+PIS on Objaverse-LVIS Balanced-102} ($98$ valid models, $51$ LVIS categories). All four metrics ``lower is better''. Mean reduction averages per-model percentage reductions, not the percentage change of pooled means. Wilcoxon signed-rank $p<10^{-10}$ on fragility and ARAP energy. \textbf{$92/98=93.9\%$ of models improve on all four metrics simultaneously.}}
\label{tab:balanced102}
\begin{tabular}{lccc c}
\toprule
Metric & UniRig & UniRig + PIS & Mean reduction & Wins \\
\midrule
Fragility            & $0.1013$ & $\mathbf{0.0635}$ & $\mathbf{+35.5\%}$ & $93/98$ \\
ARAP energy          & $0.3349$ & $\mathbf{0.1890}$ & $\mathbf{+39.3\%}$ & $94/98$ \\
Jacobian $\sigma$-ratio & $2.1889$ & $\mathbf{1.6628}$ & $\mathbf{+19.8\%}$ & $94/98$ \\
Area distortion      & $0.1632$ & $\mathbf{0.0968}$ & $\mathbf{+43.2\%}$ & $95/98$ \\
\midrule
\multicolumn{2}{l}{All-four-metrics improved} & \multicolumn{3}{c}{$92/98$ \;($93.9\%$)} \\
\bottomrule
\end{tabular}
\end{table}

%% file: tables/tab_init_agnostic.tex
\begin{table}[t]
\centering
\small
\caption{\textbf{Initializer-agnostic improvement.} Mean reduction (positive = improvement) when PIS refines weights from a parameter-free Distance-RBF heuristic and a supervised regressor (UniRig).}
\label{tab:init_agnostic}
\begin{tabular}{lcccc}
\toprule
Initializer ($n$) & Fragility & ARAP & Jacobian $\sigma$ & Area distortion \\
\midrule
Distance-RBF \,($n=102$) & $\mathbf{+62.5\%}$ & $\mathbf{+61.7\%}$ & $\mathbf{+21.8\%}$ & $\mathbf{+54.5\%}$ \\
UniRig~\cite{xu2025unirig} \,($n=98$)        & $\mathbf{+35.5\%}$ & $\mathbf{+39.3\%}$ & $\mathbf{+19.8\%}$ & $\mathbf{+43.2\%}$ \\
\bottomrule
\end{tabular}
\end{table}

%% file: tables/tab_4way.tex
\begin{table}[H]
\centering
\small
\caption{\textbf{Cross-dataset validation on RigNet} ($n=202$ manifold meshes). Lower is better for all metrics.}
\label{tab:4way}
\begin{tabular}{lcccc}
\toprule
Method & Fragility & ARAP & Jacobian $\sigma$ & Area dist.\ \\
\midrule
UniRig~\cite{xu2025unirig}  & $0.0131$ & $0.0295$ & $1.0819$ & $0.1175$ \\
UniRig + PIS \textbf{(ours)} & $\mathbf{0.0106}$ & $\mathbf{0.0228}$ & $\mathbf{1.0601}$ & $\mathbf{0.1138}$ \\
\bottomrule
\end{tabular}
\end{table}

%% file: tables/tab_pis_vs_arap.tex
\begin{table}[H]
\centering
\small
\caption{\textbf{PIS vs.\ ARAP as sole objective}, $72$ models across $36$ LVIS categories, identical hyperparameters. ``PIS wins'' counts models where PIS beats ARAP on that metric.}
\label{tab:pis_vs_arap}
\begin{tabular}{lcccc}
\toprule
Mean reduction $\uparrow$ & PIS \textbf{(ours)} & ARAP-only & Gap (pp) & PIS wins \\
\midrule
Fragility               & $\mathbf{+68.8\%}$ & $+52.3\%$ & $+16.5$ & $44/72$ \\
ARAP energy             & $\mathbf{+68.6\%}$ & $+30.2\%$ & $+38.4$ & $41/72$ \\
Jacobian $\sigma$-ratio & $\mathbf{+24.3\%}$ & $-2.5\%$  & $+26.9$ & $69/72$ \\
Volume change           & $\mathbf{+59.4\%}$ & $+24.1\%$ & $+35.3$ & $61/72$ \\
\midrule
\multicolumn{5}{l}{All four positive: PIS $\mathbf{69/72}\,(95.8\%)$; ARAP $51/72\,(70.8\%)$.} \\
\bottomrule
\end{tabular}
\end{table}

%% file: tables/tab_motion_preservation.tex
\begin{table}[H]
\centering
\small
\setlength{\tabcolsep}{3pt}
\caption{\textbf{Direct motion preservation.} Entries are medians across models, not averages over vertices or participants. Amplitude ratios and direction cosine are ideally $1$; trajectory NRMTE is ideally $0$. The initializer is the reference.}
\label{tab:motion_preservation}
\begin{tabular}{lrrrrr}
\toprule
Initialization ($n$, steps) & Global & High-motion & Part & Direction & NRMTE \\
\midrule
UniRig ($98$, $50$) & $0.9993$ & $0.9990$ & $0.9995$ & $0.9986$ & $0.0961$ \\
Artist-painted ($270$, $500$) & $0.9993$ & $1.0000$ & $0.9992$ & $1.0000$ & $0.0330$ \\
\bottomrule
\end{tabular}
\end{table}

%% file: tables/tab_other_initializers.tex
\begin{table}[t]
\centering
\small
\setlength{\tabcolsep}{4pt}
\caption{\textbf{Additional predicted initializers.} Mean held-out surface errors; lower is better. Each before/after pair shares its mesh, skeleton, and $64$ evaluation poses. RigAnything: $20$ assets/$10$ categories, $50$ PIS steps. Make-It-Animatable (MIA): $8$ compatible assets/$4$ categories, $500$ steps.}
\label{tab:other_initializers}
\begin{tabular}{lrrrrr}
\toprule
Method & ARAP & Mean edge & P95 edge & Anisotropy & Log-area \\
\midrule
RigAnything & $123.192$ & $0.0760$ & $0.2804$ & $1.3192$ & $0.1085$ \\
\quad + PIS & $23.509$ & $0.0410$ & $0.1369$ & $1.1576$ & $0.0695$ \\
MIA & $25.744$ & $0.2250$ & $0.3831$ & $1.7456$ & $0.1200$ \\
\quad + PIS & $13.734$ & $0.1704$ & $0.2407$ & $1.5888$ & $0.0957$ \\
\bottomrule
\end{tabular}
\end{table}

%% file: tables/tab_skincells_comparison.tex
\begin{table}[t]
\centering
\small
\setlength{\tabcolsep}{4pt}
\caption{\textbf{SkinCells comparison on a common subset} ($20$ assets/$10$ categories). Each error is divided by the same asset's UniRig error; we report the median across assets (lower is better). SkinCells is our independent implementation of the published formulation, not the authors' reference code. Paired differences are not statistically significant.}
\label{tab:skincells_comparison}
\begin{tabular}{lrrrrr}
\toprule
Method & ARAP & Mean edge & P95 edge & Anisotropy & Log-area \\
\midrule
SkinCells & $0.395$ & $0.859$ & $0.880$ & $0.924$ & $0.859$ \\
PIS & $0.313$ & $0.551$ & $0.582$ & $0.881$ & $0.638$ \\
\bottomrule
\end{tabular}
\end{table}

%% file: tables/tab_loss_ablation.tex
\begin{table}[H]
\centering
\small
\caption{\textbf{Loss-component ablation} on $10$ representative models (mean reduction $\uparrow$). PIS alone is the only single-loss configuration positive on all four metrics for all $10$ models. Adding a Blend-Matrix-Condition (BMC) auxiliary regularizer on top of PIS keeps the all-positive guarantee with marginal gains on volume.}
\label{tab:loss_ablation}
\begin{tabular}{lccccc}
\toprule
Loss variant & Fragility & ARAP & Jacobian $\sigma$ & Volume & All-positive \\
\midrule
\textbf{PIS} \,(ours)        & $\mathbf{+68.4\%}$ & $\mathbf{+67.4\%}$ & $\mathbf{+23.8\%}$ & $\mathbf{+56.4\%}$ & $\mathbf{10/10}$ \\
ARAP-only                    & $+44.9\%$          & $-10.7\%$          & $-6.8\%$           & $+23.8\%$          & $6/10$ \\
ARAP $+$ PIS                 & $+49.1\%$          & $-0.2\%$           & $-4.2\%$           & $+26.0\%$          & $6/10$ \\
ARAP $+$ BMC $+$ PIS         & $+48.3\%$          & $+1.6\%$           & $-3.3\%$           & $+26.9\%$          & $6/10$ \\
BMC-only                     & $+45.3\%$          & $+43.0\%$          & $+22.4\%$          & $+78.1\%$          & $9/10$ \\
BMC $+$ PIS                  & $+51.8\%$          & $+50.2\%$          & $+22.6\%$          & $+74.0\%$          & $\mathbf{10/10}$ \\
\bottomrule
\end{tabular}
\end{table}

%% file: tables/tab_lap_sweep.tex
\begin{table}[H]
\centering
\small
\caption{\textbf{Marginal effect of the Laplacian prior with PIS present.} Sweeping $\lambda_{\mathrm{lap}}\!\in\!\{0, 0.5, 2, 5, 10\}$ on $10$ representative models (mean reduction $\uparrow$, all-positive count $/10$). Removing the Laplacian loses less than $1$~pp on every metric relative to $\lambda_{\mathrm{lap}}=2$ and retains $10/10$ all-positive results. This within-sweep comparison does not establish that Laplacian-only refinement is ineffective.}
\label{tab:lap_sweep}
\begin{tabular}{cccccc}
\toprule
$\lambda_{\mathrm{lap}}$ & Fragility & ARAP & Jacobian $\sigma$ & Volume & All-positive \\
\midrule
$0$    \,(no Laplacian)        & $+70.66\%$ & $+77.51\%$ & $+21.82\%$ & $+52.62\%$ & $10/10$ \\
$0.5$                          & $+70.93\%$ & $+77.57\%$ & $+22.12\%$ & $+53.19\%$ & $10/10$ \\
$2.0$ \,(default)              & $+70.81\%$ & $+77.25\%$ & $+22.65\%$ & $+53.60\%$ & $10/10$ \\
$5.0$                          & $+70.56\%$ & $+76.61\%$ & $+23.05\%$ & $+52.98\%$ & $10/10$ \\
$10.0$                         & $+69.99\%$ & $+75.69\%$ & $+23.32\%$ & $+52.42\%$ & $10/10$ \\
\bottomrule
\end{tabular}
\end{table}

%% file: tables/tab_maxangle.tex
\begin{table}[H]
\centering
\small
\caption{\textbf{Sensitivity to pose-sampling amplitude} $\theta_{\max}$ on $40$ Objaverse models with UniRig initialization. The local second-order interpretation becomes less accurate at large pose separations; the polar midpoint remains exact below relative angle $\pi$. PIS retains positive fragility reduction at $86^\circ$. Default $\theta_{\max}\!=\!29^\circ$ is conservative, not the best setting in this sweep.}
\label{tab:maxangle}
\begin{tabular}{cccc}
\toprule
$\theta_{\max}$ (rad) & $\theta_{\max}$ ($^\circ$) & Fragility reduction & $n$ \\
\midrule
$0.25$ & $14^\circ$ & $+44.5\%$ & $40$ \\
$0.50$ & $29^\circ$ \,(default) & $+40.4\%$ & $40$ \\
$0.75$ & $43^\circ$ & $+37.7\%$ & $40$ \\
$1.00$ & $57^\circ$ & $+35.7\%$ & $40$ \\
$1.50$ & $86^\circ$ & $+32.1\%$ & $40$ \\
\bottomrule
\end{tabular}
\end{table}

%% file: tables/tab_lap_only.tex
\begin{table}[H]
\centering
\small
\caption{\textbf{Laplacian-only baseline (no PIS).} Standalone reductions on $10$ representative models; no PIS or ARAP objective is used. The separate PIS rows from other analyses are not treated as matched controls for this run.}
\label{tab:lap_only}
\begin{tabular}{lccccc}
\toprule
Configuration & Frag.\ $\uparrow$ & ARAP $\uparrow$ & Jac.\ $\uparrow$ & Vol.\ $\uparrow$ & All-pos.\ $/n$ \\
\midrule
Laplacian-only ($\lambda_{\mathrm{lap}}\!=\!2$)              & $+46.8\%$ & $+51.1\%$ & $+24.4\%$ & $+59.3\%$ & $10/10$ \\
\bottomrule
\end{tabular}
\end{table}

%% file: tables/tab_pose_gen.tex
\begin{table}[H]
\centering
\small
\caption{\textbf{Pose-distribution generalization.} Training and evaluation amplitudes vary over a $2\!\times\!4$ grid on $10$ representative models (mean reduction $\uparrow$). Each amplitude bounds endpoint rotations. Off-diagonal cells measure transfer. Training at $0.10$ and evaluating at $0.50$, $1.00$, and $1.50$ corresponds to $5\!\times$, $10\!\times$, and $15\!\times$ amplitude shifts; fragility and ARAP reductions remain positive.}
\label{tab:pose_gen}
\begin{tabular}{cccccc}
\toprule
$\theta_{\max}^{\mathrm{train}}$ & $\theta_{\max}^{\mathrm{eval}}$ & Frag.\ $\uparrow$ & ARAP $\uparrow$ & Jac.\ $\uparrow$ & Vol.\ $\uparrow$ \\
\midrule
$0.10$  & $0.10$ \textbf{(matched)} & $+67.5\%$ & $+78.2\%$ & $+13.3\%$ & $+79.2\%$ \\
  & $0.50$ & $+68.9\%$ & $+73.9\%$ & $+24.3\%$ & $+53.1\%$ \\
  & $1.00$ & $+64.5\%$ & $+67.1\%$ & $+43.7\%$ & $+21.7\%$ \\
  & $1.50$ & $+58.6\%$ & $+60.3\%$ & $+52.3\%$ & $-4.2\%$ \\
$0.50$  & $0.10$ & $+73.6\%$ & $+84.7\%$ & $+13.0\%$ & $+74.5\%$ \\
  & $0.50$ \textbf{(matched)} & $+75.5\%$ & $+81.6\%$ & $+23.4\%$ & $+59.6\%$ \\
  & $1.00$ & $+72.1\%$ & $+77.1\%$ & $+44.7\%$ & $+40.2\%$ \\
  & $1.50$ & $+67.3\%$ & $+72.9\%$ & $+53.4\%$ & $+23.6\%$ \\
\bottomrule
\end{tabular}
\end{table}

%% file: tables/tab_gait_eval.tex
\begin{table}[H]
\centering
\small
\caption{\textbf{Generalization to a correlated walking-gait pose distribution.} PIS is trained at the standard independent-joint distribution; the four geometric metrics are then re-evaluated under (a) the same matched random distribution and (b) a correlated walking-gait distribution where joint angles are coupled by the kinematic chain (\texttt{build\_gait\_trajectory}, $24$ frames at $35^\circ$ amplitude). Aggregated over the $9$ representative models with non-degenerate gait baselines (\texttt{slime}'s near-spherical body has near-zero gait deformation; the baseline metric is at floating-point noise so the percent reduction is undefined and we report it separately). Reductions on gait are at least as large as on the matched random distribution---PIS is not overfitting its training pose distribution.}
\label{tab:gait_eval}
\begin{tabular}{lcccc}
\toprule
Eval distribution & Frag.\ $\uparrow$ & ARAP $\uparrow$ & Jac.\ $\uparrow$ & Vol.\ $\uparrow$ \\
\midrule
Matched random (endpoint bound $0.5$ rad)            & $+75.3\%$ & $+81.5\%$ & $+23.4\%$ & $+59.5\%$ \\
Correlated walking gait \,(mean over $9$ clean models)        & $\mathbf{+66.8\%}$ & $\mathbf{+87.5\%}$ & $\mathbf{+23.2\%}$ & $\mathbf{+71.0\%}$ \\
Correlated walking gait \,(median over $9$ clean models)      & $+89.3\%$ & $+93.3\%$ & $+11.4\%$ & $+73.5\%$ \\
\bottomrule
\end{tabular}
\end{table}

%% file: tables/tab_l1_floor.tex
\begin{table}[H]
\centering
\small
\caption{\textbf{L1 to artist GT is at the noise floor on UniRig predictions.} On RigNet's official test split ($n=270$), no training-free post-processing of UniRig's weights moves Skin L1 by more than $10^{-4}$. We sweep three families of post-processors. Skin L1 is the per-(vertex,bone) absolute deviation from artist-painted GT.}
\label{tab:l1floor}
\begin{tabular}{lcc}
\toprule
Post-processor & Mean Skin L1 & $\Delta$ vs.\ baseline \\
\midrule
UniRig (baseline)                                & $0.12006$ & --- \\
\midrule
\;Laplacian smoothing ($\alpha\!\in\![0.1,1.0]$, iter\,$\in[1,50]$) & $0.12006$ & $\pm 0.00000$ \\
\;Top-$k$ sparsify ($k=3$, best of $\{1,2,3,4\}$)         & $0.12004$ & $-0.00002$ \;($-0.02\%$) \\
\;k-NN inverse-distance interpolation ($k\!\in\![2,24]$) & $0.12010$ & $+0.00003$ \;(worse) \\
\;k-NN $+$ Laplacian (combined)                          & $0.12006$ & $0.00000$ \\
\midrule
UniRig + PIS \textbf{(ours)}                              & $0.12006$ & $\pm 0.00000$ \\
\bottomrule
\end{tabular}
\end{table}

%% file: tables/tab_tearrecover.tex
\begin{table}[H]
\centering
\small
\caption{\textbf{Legacy AR-GS recovery measurements, not PIS-only results.} Reduction relative to corrupted initialization is $100(1-f_{\mathrm{rec}}/f_{\mathrm{cor}})\%$, not recovery of the gap to the reference. Dog values are backed by job 2047 ($0.0690/0.3678/0.0663$) and agree with the original run-directory statistics at the displayed precision; cat values use its archived run-directory statistics. Percentages are computed before table rounding.}
\label{tab:tear}
\begin{tabular}{lcccc}
\toprule
& Good $f$ & Corrupted ($\Uparrow$) & Recovered & Reduction \\
\midrule
Dog & $0.069$ & $0.368$ ($5.3\!\times$) & $\mathbf{0.066}$ & $\mathbf{82.0\%}$ \\
Cat & $0.075$ & $0.301$ ($4.0\!\times$) & $\mathbf{0.176}$ & $\mathbf{41.6\%}$ \\
\bottomrule
\end{tabular}
\end{table}

%% file: tables/tab_runtime.tex
\begin{table}[H]
\centering
\small
\caption{\textbf{Original offline wall-clock measurements} on $10$ Objaverse models ($V\!\in\!\{537,\dots,19416\}$). These mean times are distinct from supplementary optimization-only median timings.}
\label{tab:runtime}
\begin{tabular}{lcc}
\toprule
Method & Mean time / model & Evaluation scope \\
\midrule
Distance-RBF init                                & $69$ ms  & $10$ assets \\
PIS \textbf{(ours, $500$ iter)}                  & $36.1$ s & $10$ assets \\
\bottomrule
\end{tabular}
\end{table}

%% file: tables/tab_balanced102_by_category.tex
{\small
\begin{longtable}{lrcccc}
\caption{\textbf{UniRig $\to$ UniRig+PIS: per-LVIS-category breakdown.} Mean of per-model percentage reductions over $98$ valid initializations across $51$ categories. $N$ is the number of valid models in each category. Positive means improvement; fragility improves in $50/51$ category means.}\label{tab:balanced102_by_category}\\
\toprule
Category & $N$ & Frag.\ $\uparrow$ & ARAP $\uparrow$ & Jac.\ $\uparrow$ & Vol.\ $\uparrow$ \\
\midrule
\endfirsthead
\multicolumn{6}{l}{\footnotesize\em continued from previous page}\\
\toprule
Category & $N$ & Frag.\ $\uparrow$ & ARAP $\uparrow$ & Jac.\ $\uparrow$ & Vol.\ $\uparrow$ \\
\midrule
\endhead
\bottomrule
\multicolumn{6}{r}{\footnotesize\em continued on next page}\\
\endfoot
\bottomrule
\endlastfoot
Christmas\_tree & 2 & $+29.0\%$ & $+31.6\%$ & $+20.7\%$ & $+56.2\%$ \\
airplane & 2 & $+47.2\%$ & $+50.9\%$ & $+38.6\%$ & $+52.3\%$ \\
armchair & 2 & $+29.4\%$ & $+30.6\%$ & $+7.1\%$ & $+31.8\%$ \\
bear & 2 & $+43.2\%$ & $+49.4\%$ & $+26.3\%$ & $+51.0\%$ \\
bed & 2 & $+94.3\%$ & $+96.0\%$ & $+25.3\%$ & $+79.5\%$ \\
bench & 2 & $+33.8\%$ & $+35.6\%$ & $+18.0\%$ & $+28.6\%$ \\
bicycle & 2 & $+87.9\%$ & $+92.7\%$ & $+55.6\%$ & $+87.2\%$ \\
boat & 2 & $+46.7\%$ & $+49.1\%$ & $+25.4\%$ & $+54.6\%$ \\
butterfly & 2 & $+9.7\%$ & $-4.7\%$ & $-14.0\%$ & $+12.6\%$ \\
cabinet & 1 & $+86.1\%$ & $+87.3\%$ & $+38.1\%$ & $+85.1\%$ \\
car\_(automobile) & 2 & $+85.1\%$ & $+85.3\%$ & $+39.6\%$ & $+85.0\%$ \\
cat & 2 & $+17.5\%$ & $+37.3\%$ & $+14.0\%$ & $+26.9\%$ \\
chair & 2 & $+25.1\%$ & $+27.4\%$ & $+11.7\%$ & $+47.2\%$ \\
cow & 2 & $+75.2\%$ & $+91.0\%$ & $+59.2\%$ & $+74.4\%$ \\
dog & 2 & $+16.6\%$ & $+19.5\%$ & $+13.2\%$ & $+24.4\%$ \\
doll & 2 & $+16.0\%$ & $+21.4\%$ & $+13.8\%$ & $+37.4\%$ \\
dolphin & 2 & $+30.1\%$ & $+37.9\%$ & $+29.9\%$ & $+46.1\%$ \\
duck & 2 & $+13.8\%$ & $+14.3\%$ & $+9.9\%$ & $+20.8\%$ \\
eagle & 2 & $+43.0\%$ & $+45.1\%$ & $+26.6\%$ & $+47.7\%$ \\
elephant & 2 & $+29.5\%$ & $+36.4\%$ & $+16.1\%$ & $+27.9\%$ \\
fish & 2 & $+49.1\%$ & $+50.5\%$ & $+35.9\%$ & $+46.0\%$ \\
frog & 2 & $+26.3\%$ & $+30.1\%$ & $+19.6\%$ & $+37.8\%$ \\
giraffe & 2 & $+31.6\%$ & $+34.6\%$ & $+19.7\%$ & $+45.9\%$ \\
gun & 1 & $+68.3\%$ & $+72.8\%$ & $+34.7\%$ & $+59.5\%$ \\
hammer & 2 & $+10.6\%$ & $+6.1\%$ & $+5.0\%$ & $+57.6\%$ \\
horse & 2 & $+7.7\%$ & $+9.8\%$ & $+5.5\%$ & $+21.1\%$ \\
knife & 2 & $+37.0\%$ & $+53.6\%$ & $+14.7\%$ & $+36.6\%$ \\
lamp & 2 & $+27.9\%$ & $+29.8\%$ & $+7.5\%$ & $+33.8\%$ \\
lion & 2 & $+18.9\%$ & $+23.3\%$ & $+10.3\%$ & $+22.7\%$ \\
lizard & 2 & $+20.6\%$ & $+21.5\%$ & $+11.2\%$ & $+36.8\%$ \\
monkey & 2 & $+43.0\%$ & $+47.5\%$ & $+31.3\%$ & $+54.7\%$ \\
motorcycle & 2 & $+72.2\%$ & $+78.8\%$ & $+38.2\%$ & $+69.6\%$ \\
owl & 2 & $+37.5\%$ & $+44.0\%$ & $+18.2\%$ & $+35.2\%$ \\
parrot & 2 & $+23.2\%$ & $+27.5\%$ & $+7.8\%$ & $+30.5\%$ \\
penguin & 2 & $+24.8\%$ & $+34.7\%$ & $+20.7\%$ & $+41.1\%$ \\
rabbit & 2 & $+36.8\%$ & $+41.1\%$ & $+25.1\%$ & $+49.5\%$ \\
scissors & 2 & $+36.6\%$ & $+34.4\%$ & $+20.7\%$ & $+45.2\%$ \\
shark & 2 & $+46.6\%$ & $+51.1\%$ & $+22.4\%$ & $+47.5\%$ \\
sheep & 1 & $+10.7\%$ & $+10.0\%$ & $+8.2\%$ & $+41.1\%$ \\
snake & 2 & $+26.7\%$ & $+27.7\%$ & $+14.8\%$ & $+38.3\%$ \\
sofa & 2 & $+49.8\%$ & $+56.6\%$ & $+28.6\%$ & $+55.6\%$ \\
spider & 2 & $+74.7\%$ & $+78.6\%$ & $+36.0\%$ & $+65.1\%$ \\
squirrel & 2 & $+42.7\%$ & $+51.7\%$ & $+20.7\%$ & $+36.3\%$ \\
sword & 1 & $+4.7\%$ & $+3.8\%$ & $+1.0\%$ & $+51.8\%$ \\
table & 2 & $-18.4\%$ & $-21.1\%$ & $-4.7\%$ & $-7.8\%$ \\
teddy\_bear & 2 & $+11.2\%$ & $+12.6\%$ & $+7.5\%$ & $+24.4\%$ \\
tiger & 2 & $+17.3\%$ & $+25.7\%$ & $+7.5\%$ & $+13.1\%$ \\
truck & 2 & $+53.2\%$ & $+52.7\%$ & $+25.7\%$ & $+67.8\%$ \\
turtle & 2 & $+33.3\%$ & $+41.6\%$ & $+16.9\%$ & $+25.9\%$ \\
wolf & 2 & $+8.7\%$ & $+8.8\%$ & $+4.8\%$ & $+35.0\%$ \\
zebra & 2 & $+32.6\%$ & $+37.8\%$ & $+21.6\%$ & $+39.3\%$ \\
\end{longtable}
}

%% file: additional_evidence.tex
\section{Polar midpoint and rigid-motion controls}
\label{app:midpoint_control}

\paragraph{Exact midpoint identity.}
Let $Q=R_1^\top R_2=\exp(\Omega)$ with principal rotation angle $\alpha<\pi$.
Then
\begin{equation}
\tfrac12(R_1+R_2)
=R_1\exp(\Omega/2)\,
\underbrace{\tfrac12\!\left[\exp(-\Omega/2)+\exp(\Omega/2)\right]}_{H}.
\end{equation}
$H$ is symmetric positive definite: its eigenvalues are $1$ and
$\cos(\alpha/2)$ (twice). Thus this is the polar decomposition, and the
orthogonal factor is precisely the geodesic midpoint
$R_1\exp(\Omega/2)$. No approximation in $\alpha$ is needed for this identity.
At $\alpha=\pi$, the arithmetic mean is singular and the unique-midpoint
argument no longer applies. Our bounded endpoint rotations avoid this case.
Sampling and midpoint computation are not differentiation variables; only
the skinning weights are optimized.

\paragraph{Existing numerical controls.}
For $10{,}000$ rotation pairs with endpoint angles bounded by $0.5$~rad,
the largest observed relative angle is $0.955$~rad and the minimum singular
value of the arithmetic mean is $0.888$. The maximum angular discrepancy
between polar and an independently implemented geodesic midpoint is
$2.98\times10^{-8}$~rad; maximum orthogonality and determinant errors are
$5.44\times10^{-16}$ and $4.44\times10^{-16}$, respectively.
These establish numerical agreement in the tested regime, not a need to
differentiate through rotations.

The surface-error control applies $256$ global rigid transformations in
float64. Maximum P95 edge-strain and ARAP membrane errors are
$4.22\times10^{-16}$ and $3.28\times10^{-21}$. A non-rigid scaling of one
coordinate by $1.25$ gives positive errors. These controls concern the
rigid-invariant surface diagnostics below, not the PIS residual or the
normal-direction component of fragility.

\section{Direct motion-preservation protocol and results}
\label{app:motion_details}

\paragraph{Protocol and iteration budgets.}
The supplementary tests keep each mesh and skeleton fixed, optimize weights
with the same PIS residual, and use $16$ pose pairs per optimization step,
Adam at $0.05$, and spatial regularization weight $2.0$. No attachment-to-initial
weight penalty is used. Each local endpoint rotation has random axis and
angle in $[-0.5,0.5]$~rad; the root is fixed. Evaluation uses $64$ independently
seeded poses shared by each before/after pair. The UniRig Balanced-98,
RigAnything, and valid Blender tests use $50$ steps; artist-painted RigNet
and MIA tests use $500$. These budgets are stated separately from the
original $500$-step benchmark and its wall-clock timing.

\paragraph{Motion diagnostics.}
Let $D_{ti}^{0}=X_{ti}^{0}-v_i$ and $D_{ti}^{*}=X_{ti}^{*}-v_i$ be
rest-to-pose displacements before and after refinement. For a vertex subset
$\mathcal V$,
\begin{equation}
a_{\mathcal V}=
\frac{\left(\sum_{t,i\in\mathcal V}\|D_{ti}^{*}\|^2\right)^{1/2}}
{\left(\sum_{t,i\in\mathcal V}\|D_{ti}^{0}\|^2\right)^{1/2}},
\qquad
\mathrm{NRMTE}=
\frac{\|X^*-X^0\|_F}{\|D^0\|_F}.
\end{equation}
Global amplitude uses all vertices. High-motion vertices are the top
quartile of initial displacement norms; blend-region vertices have
$\max_jw_{ij}^{0}<0.9$. Vertices with initial displacement below $10^{-5}$
times the rest bounding-box diagonal are excluded when defining these
subsets. Part-centroid amplitude is the median ratio across dominant-bone
groups with at least eight vertices. Direction cosine averages, over
high-motion vertices, the cosine between each vertex's flattened
before/after trajectory. Activity-weighted attachment compares mean
bone-induced displacement weighted by the original and refined weights,
using at most $2{,}048$ deterministically sampled vertices. All table
entries aggregate these per-model statistics across models.

\paragraph{Statistics and outliers.}
The statistical unit is the model, never a vertex, pose, or frame.
The $95\%$ intervals for medians use $10{,}000$ model-bootstrap resamples.
TOST is applied to mean log amplitude ratios with bounds
$[\log(0.95),\log(1.05)]$ at significance $0.05$. This tests aggregate
equivalence of the geometric mean, not equivalence of every individual
model. Surface comparisons use one-sided paired Wilcoxon tests with Holm
correction over the five surface metrics; the SkinCells comparison instead
uses two-sided paired tests.

\begin{table}[ht]
\centering
\small
\setlength{\tabcolsep}{4pt}
\caption{\textbf{UniRig-initialized motion diagnostics} ($n=98$, $50$ steps).
Intervals and within-margin counts are model-level. The ideal amplitude ratio is $1$.}
\label{tab:motion_detailed}
\begin{tabular}{lrrr}
\toprule
Diagnostic & Median & $95\%$ bootstrap CI & Within $[0.95,1.05]$ \\
\midrule
Global amplitude & $0.9993$ & $[0.9978,0.9999]$ & $88/98$ \\
High-motion amplitude & $0.9990$ & $[0.9968,0.9998]$ & $90/98$ \\
Blend-region amplitude & $0.9988$ & $[0.9974,1.0003]$ & $83/98$ \\
Part-centroid amplitude & $0.9995$ & $[0.9989,0.9999]$ & $88/98$ \\
Activity-weighted attachment & $0.9998$ & --- & $84/98$ \\
\bottomrule
\end{tabular}
\end{table}

For artist-painted RigNet weights, global amplitude is $0.9993$
($95\%$ CI $[0.9990,0.9996]$), with $267/270$ within $\pm5\%$;
the high-motion count is $268/270$, and the part-centroid count is $266/270$.
This supports preservation on already-good rigs, but does not rule out
individual changes. Generated-weight inputs show larger exceptions: the
zebra case has global/high-motion amplitude ratios $0.907/0.880$ and
direction cosine $0.960$. Such cases are not evidence of artifact removal
without motion change.

\paragraph{Rigid-invariant surface diagnostics.}
For each pose we measure absolute edge strain
$|\|e'\|/\|e\|-1|$ (mean and 95th percentile over edges);
ARAP membrane energy
$\tfrac12[(s_1-1)^2+(s_2-1)^2]$;
anisotropy $s_1/s_2$; and absolute log-area change
$|\log(s_1s_2)|$, where $s_1\geq s_2$ are singular values of the
triangle's $3\times2$ tangent-plane deformation gradient.
Face errors are averaged over valid faces, then over held-out poses.
Zero-area/sliver rest triangles with
$2\sqrt3\,\|e_1\times e_2\|/(\|e_1\|^2+\|e_2\|^2+\|e_3\|^2)\leq10^{-4}$
and edges shorter than $10^{-7}$ bounding-box diagonals are excluded
from these supplementary surface diagnostics. These measures are not
numerically interchangeable with the original four-metric evaluation.

\begin{table}[ht]
\centering
\small
\setlength{\tabcolsep}{4pt}
\caption{\textbf{Held-out surface errors on Balanced-98} ($50$ steps).
Reduction is the median of per-model percentage reductions; it is not the
percentage reduction of the pooled mean.}
\label{tab:supp_surface}
\begin{tabular}{lrrr}
\toprule
Metric & Median reduction & Models improved & Holm $p$ \\
\midrule
ARAP membrane & $62.6\%$ & $82/98$ & $6.93\times10^{-9}$ \\
Mean edge strain & $40.5\%$ & $92/98$ & $2.12\times10^{-14}$ \\
P95 edge strain & $41.4\%$ & $94/98$ & $2.55\times10^{-15}$ \\
Anisotropy & $10.2\%$ & $91/98$ & $2.63\times10^{-13}$ \\
Absolute log-area & $33.5\%$ & $92/98$ & $2.88\times10^{-15}$ \\
\bottomrule
\end{tabular}
\end{table}

ARAP illustrates the importance of reporting robust and aggregate
statistics separately: although $82/98$ models improve and the median
reduction is $62.6\%$, the mean raw error rises from $426.422$ to
$455.285$ ($6.77\%$ worse) because of outliers. We do not claim uniform
or mean ARAP improvement in this $50$-step supplementary test. The
original $500$-step table uses a different evaluation protocol.

\section{Additional-initializer and SkinCells evaluation details}
\label{app:additional_details}

\paragraph{Generality and its limits.}
RigAnything is evaluated on $20$ assets from $10$ categories with its own
predicted skeletons and weights; MIA uses eight compatible assets from four
categories. Within each before/after pair, the skeleton and evaluation poses
are unchanged. RigAnything's median global/high-motion/part ratios are
$0.9746/0.9788/0.9764$; $16/20$ global ratios lie within $\pm5\%$ and median
NRMTE is $0.1204$. MIA's ratios are $0.9821/0.9892/0.9934$ with $7/8$
global ratios within $\pm5\%$ and median NRMTE $0.1480$. MIA does not pass
the aggregate global-motion equivalence test. Its five surface comparisons
give Holm $p=0.0195$, but the small sample and motion outlier limit the claim.

\paragraph{Blender Bone Heat.}
Blender~4.3 Automatic Weights is tested on $20$ generated meshes; nine
produce valid paired outputs. The other eleven either emit Blender's
failure warning or leave more than $10\%$ of vertices without a deform
group. On the nine valid outputs, $50$-step PIS gives the mean errors below.
Only P95 edge strain survives Holm correction ($p=0.0195$); all other
corrected $p$ values are at least $0.109$.

\begin{table}[ht]
\centering
\small
\setlength{\tabcolsep}{4pt}
\caption{\textbf{Compatibility with valid Blender Bone Heat weights}
($9/20$ assets). Lower surface error is better.}
\begin{tabular}{lrrrrr}
\toprule
Method & ARAP & Mean edge & P95 edge & Anisotropy & Log-area \\
\midrule
Blender & $4.940$ & $0.0641$ & $0.2426$ & $1.2493$ & $0.0865$ \\
\quad + PIS & $1.487$ & $0.0452$ & $0.1551$ & $1.1947$ & $0.0758$ \\
\bottomrule
\end{tabular}
\end{table}

Median global/high-motion amplitude ratios are $0.9932/0.9981$;
only $5/9$ global and $6/9$ high-motion ratios lie within $\pm5\%$.
This is a compatibility check on valid outputs, not evidence of
universal motion preservation or statistical dominance over Blender.

\paragraph{SkinCells implementation and protocol.}
The independent implementation follows public SkinCells~\cite{skincells2025}
v2 Eqs.~2--8, including the literal one-based $D_l$ boundary. It uses six
sites per joint, at most four influences per vertex, Adam at $10^{-3}$,
$1{,}500$ steps, a $1{,}024$-pose pool with batches of $16$, and loss weights
$1$, $6{,}000$, and $1$ for deformation, location, and sparsity.
The shared subset has two assets each from bear, cat, cow, dog, elephant,
giraffe, horse, monkey, rabbit, and zebra categories. Both methods use
the same UniRig skeletons and $64$ held-out poses. PIS uses $50$ steps;
the methods are not compared at equal iteration counts.

For each metric and model we divide the method's error by the same
model's UniRig error, then report the median normalized error in
Table~\ref{tab:skincells_comparison}. Two-sided paired Wilcoxon $p$ values
on absolute model errors are $0.812$ (ARAP), $0.245$ (mean edge),
$0.177$ (P95 edge), $0.452$ (anisotropy), and $0.430$ (log-area).
Thus the smaller PIS medians do not establish a statistically significant
advantage. The observed median global motion ratios are $0.9991$ for PIS
and $0.9807$ for SkinCells, with $18/20$ and $10/20$ within $\pm5\%$.
Results from one independent implementation should not be read as
exhausting the performance of the authors' implementation.

\paragraph{Volumetric BBW: output availability, not a selected quality comparison.}
The strict pipeline uses TetGen followed by libigl volumetric BBW; a
surface-triangle biharmonic solve is not counted as volumetric BBW.
Six usable outputs are recorded among the $98$ benchmark targets
($6.1\%$ observed output availability). There are $63$ explicit failure
records, including self-intersections, and $29$ targets without a terminal
status record. We therefore do not classify all $92$ remaining assets
as confirmed failures or timeouts, nor claim a completed $98$-asset
failure-rate audit. Reporting quality only on the six successes would
also select unusually tractable inputs. PIS's $98/98$ refinement result
is conditional on having a valid UniRig skeleton and weights.

\paragraph{Runtime scope.}
The original $36.1$~s number is a mean offline wall-clock measurement at
$500$ steps (Table~\ref{tab:runtime}). Supplementary records report
optimization-only median times of $0.628$~s for $50$ steps and $5.990$~s
for $500$ on Balanced-98, excluding loading and evaluation. These
implementation- and scope-specific timings must not be compared directly
with the original wall-clock mean or described as millisecond preprocessing.
Both protocols leave the playback LBS operator unchanged.

%% file: checklist.tex
\section*{NeurIPS Paper Checklist}

\begin{enumerate}

\item {\bf Claims}
    \item[] Question: Do the main claims made in the abstract and introduction accurately reflect the paper's contributions and scope?
    \item[] Answer: \answerYes{}
    \item[] Justification: The original headline geometric results are supported by Table~\ref{tab:balanced102}; additional motion and initializer results appear in Secs.~\ref{sec:motion}--\ref{sec:additional}. The abstract distinguishes weight refinement from skeleton repair and does not claim a human perceptual result.

\item {\bf Limitations}
    \item[] Question: Does the paper discuss the limitations of the work performed by the authors?
    \item[] Answer: \answerYes{}
    \item[] Justification: Secs.~\ref{sec:why} and~\ref{sec:motion} distinguish valid rotational curvature from artifacts and report motion outliers. Appendix~\ref{app:limitations} discusses fixed-skeleton scope, sample sizes, perceptual limitations, and the qualified BBW audit.

\item {\bf Theory assumptions and proofs}
    \item[] Question: For each theoretical result, does the paper provide the full set of assumptions and a complete (and correct) proof?
    \item[] Answer: \answerYes{}
    \item[] Justification: Lemma~\ref{lem:taylor} uses smooth geodesic paths and a fourth-order Taylor remainder; Proposition~\ref{prop:zeros} gives the pure-PIS quadratic's zero-loss and simplex optimality conditions with proof. Appendix~\ref{app:midpoint_control} proves exact polar/geodesic midpoint agreement below the antipodal angle.

    \item {\bf Experimental result reproducibility}
    \item[] Question: Does the paper fully disclose all the information needed to reproduce the main experimental results of the paper to the extent that it affects the main claims and/or conclusions of the paper (regardless of whether the code and data are provided or not)?
    \item[] Answer: \answerYes{}
    \item[] Justification: Algorithm~\ref{alg:pis} gives the original procedure; the supplementary budgets, held-out poses, metric definitions, and statistical unit are specified in Appendices~\ref{app:motion_details}--\ref{app:additional_details}. The BBW audit explicitly distinguishes recorded successes, failures, and unresolved targets.

\item {\bf Open access to data and code}
    \item[] Question: Does the paper provide open access to the data and code, with sufficient instructions to faithfully reproduce the main experimental results, as described in supplemental material?
    \item[] Answer: \answerNo{}
    \item[] Justification: Code, main-table runners, and result records are public at \url{https://github.com/Fugtemypt123/PIS}. A complete self-contained data and artifact bundle is not provided; third-party assets and predictor checkpoints are obtained separately under their respective licenses. Reproduction details and supplementary protocols are described in the paper and appendices.

\item {\bf Experimental setting/details}
    \item[] Question: Does the paper specify all the training and test details (e.g., data splits, hyperparameters, how they were chosen, type of optimizer) necessary to understand the results?
    \item[] Answer: \answerYes{}
    \item[] Justification: Sec.~\ref{sec:setup} and the original appendices specify the benchmarks and $500$-step baseline protocol. Supplementary tests explicitly separate $50$- and $500$-step budgets, fixed skeletons, and independently seeded $64$-pose evaluation (Appendix~\ref{app:motion_details}).

\item {\bf Experiment statistical significance}
    \item[] Question: Does the paper report error bars suitably and correctly defined or other appropriate information about the statistical significance of the experiments?
    \item[] Answer: \answerYes{}
    \item[] Justification: The original results include paired tests and percentile bands. Supplementary analyses use model-bootstrap intervals, paired Wilcoxon tests with Holm correction, and TOST on log motion ratios; nonsignificant SkinCells differences and individual motion failures are reported explicitly.

\item {\bf Experiments compute resources}
    \item[] Question: For each experiment, does the paper provide sufficient information on the computer resources (type of compute workers, memory, time of execution) needed to reproduce the experiments?
    \item[] Answer: \answerYes{}
    \item[] Justification: Appendix~\ref{app:runtime} gives the original H200 wall-clock measurements; Appendix~\ref{app:additional_details} separates these from optimization-only timings. The reported measurements do not include a complete accounting of exploratory and failed runs.

\item {\bf Code of ethics}
    \item[] Question: Does the research conducted in the paper conform, in every respect, with the NeurIPS Code of Ethics \url{https://neurips.cc/public/EthicsGuidelines}?
    \item[] Answer: \answerYes{}
    \item[] Justification: The reported experiments use public 3D resources and numerical optimization. No human-subject results are reported in this version; the camera-ready paper identifies its authors and includes funding and competing-interest disclosures.

\item {\bf Broader impacts}
    \item[] Question: Does the paper discuss both potential positive societal impacts and negative societal impacts of the work performed?
    \item[] Answer: \answerNA{}
    \item[] Justification: PIS is a numerical method for refining linear-blend skinning weights on 3D meshes. It is downstream of mesh and rigging predictors, does not produce new images or videos of humans, and has no direct path to applications such as deepfakes, surveillance, or automated decision-making affecting individuals. The likely use is animator productivity for film, games, and AR/VR pipelines.

\item {\bf Safeguards}
    \item[] Question: Does the paper describe safeguards that have been put in place for responsible release of data or models that have a high risk for misuse (e.g., pre-trained language models, image generators, or scraped datasets)?
    \item[] Answer: \answerNA{}
    \item[] Justification: The released artifacts are skinning-weight matrices and a Python implementation of a numerical optimizer. Neither is a high-risk asset class (not a generative model, not a scraped dataset of human content).

\item {\bf Licenses for existing assets}
    \item[] Question: Are the creators or original owners of assets (e.g., code, data, models), used in the paper, properly credited and are the license and terms of use explicitly mentioned and properly respected?
    \item[] Answer: \answerYes{}
    \item[] Justification: Objaverse~\cite{deitke2023objaverse,deitke2023objaversexl}, RigNet~\cite{xu2020rignet}, UniRig~\cite{xu2025unirig}, BBW~\cite{jacobson2011bbw}, and Make-It-Animatable~\cite{guo2025makeitanimatable} are all cited; we use them under their public licenses (Objaverse: ODC-By; UniRig and RigNet code under the licenses provided by their authors). PyTorch3D~\cite{ravi2020pytorch3d} (BSD) is used for differentiable rendering and forward kinematics.

\item {\bf New assets}
    \item[] Question: Are new assets introduced in the paper well documented and is the documentation provided alongside the assets?
    \item[] Answer: \answerYes{}
    \item[] Justification: Two new assets: (i) the \emph{Balanced-102} benchmark---a stratified sample of $102$ Objaverse assets across $51$ LVIS categories---is documented in Sec.~\ref{sec:setup} and Appendix~\ref{app:bycategory}, with per-model result records in the public repository; (ii) the PIS reference implementation---algorithm in Appendix~\ref{app:alg}, hyperparameters in Sec.~\ref{sec:opt} and Appendix~\ref{app:repro}, and public code at \url{https://github.com/Fugtemypt123/PIS}.

\item {\bf Crowdsourcing and research with human subjects}
    \item[] Question: For crowdsourcing experiments and research with human subjects, does the paper include the full text of instructions given to participants and screenshots, if applicable, as well as details about compensation (if any)?
    \item[] Answer: \answerNA{}
    \item[] Justification: No crowdsourcing or human-subject results are reported in this manuscript.

\item {\bf Institutional review board (IRB) approvals or equivalent for research with human subjects}
    \item[] Question: Does the paper describe potential risks incurred by study participants, whether such risks were disclosed to the subjects, and whether Institutional Review Board (IRB) approvals (or an equivalent approval/review based on the requirements of your country or institution) were obtained?
    \item[] Answer: \answerNA{}
    \item[] Justification: No human-subject study is included in the reported experiments; no claim about an unreported study's ethics approval is made.

\item {\bf Declaration of LLM usage}
    \item[] Question: Does the paper describe the usage of LLMs if it is an important, original, or non-standard component of the core methods in this research? Note that if the LLM is used only for writing, editing, or formatting purposes and does \emph{not} impact the core methodology, scientific rigor, or originality of the research, declaration is not required.
    \item[] Answer: \answerNA{}
    \item[] Justification: The reported PIS method is a numerical optimizer, and the reported evaluations use geometric and trajectory diagnostics rather than an LLM as a core method or evaluator.

\end{enumerate}

%% file: refs.bib
@String(CVPR= {IEEE Conf. Comput. Vis. Pattern Recog.})

@String(ICCV= {Int. Conf. Comput. Vis.})

@String(ECCV= {Eur. Conf. Comput. Vis.})

@String(NIPS= {Adv. Neural Inform. Process. Syst.})

@String(TOG= {ACM Trans. Graph.})

@String(ICLR = {Int. Conf. Learn. Represent.})

@String(CGF  = {Comput. Graph. Forum})

@String(CVPR  = {CVPR})

@String(ICCV  = {ICCV})

@String(ECCV  = {ECCV})

@String(NIPS  = {NeurIPS})

@String(TOG   = {ACM TOG})

@String(ICLR  = {ICLR})

@inproceedings{kavan2007dqs,
  title={Skinning with Dual Quaternions},
  author={Kavan, Ladislav and Collins, Steven and {\v{Z}}{\'a}ra, Ji{\v{r}}{\'\i} and O'Sullivan, Carol},
  booktitle={Proceedings of the 2007 Symposium on Interactive 3D Graphics and Games (I3D)},
  pages={39--46},
  year={2007}
}

@inproceedings{lewis2000psd,
  title={Pose Space Deformation: A Unified Approach to Shape Interpolation and Skeleton-Driven Deformation},
  author={Lewis, J. P. and Cordner, Matt and Fong, Nickson},
  booktitle={Proceedings of SIGGRAPH},
  pages={165--172},
  year={2000}
}

@inproceedings{sorkine2007arap,
  title={As-Rigid-As-Possible Surface Modeling},
  author={Sorkine, Olga and Alexa, Marc},
  booktitle={Symposium on Geometry Processing (SGP)},
  pages={109--116},
  year={2007}
}

@article{jacobson2011bbw,
  title={Bounded Biharmonic Weights for Real-Time Deformation},
  author={Jacobson, Alec and Baran, Ilya and Popovi{\'c}, Jovan and Sorkine, Olga},
  journal=TOG,
  volume={30},
  number={4},
  pages={78:1--78:8},
  year={2011}
}

@article{baran2007pinocchio,
  title={Automatic Rigging and Animation of 3D Characters},
  author={Baran, Ilya and Popovi{\'c}, Jovan},
  journal=TOG,
  volume={26},
  number={3},
  pages={72},
  year={2007}
}

@misc{eisemann2018skinningpatent,
  title={Linear Blend Skinning Weight Optimization Utilizing Skeletal Pose Sampling},
  author={Eisemann, Elmar and Thiery, Jean-Marc},
  year={2018},
  howpublished={U.S. Patent US10061871B2, granted August 28, 2018},
  url={https://patents.google.com/patent/US10061871B2/en}
}

@article{skincells2025,
  title={{SkinCells}: Sparse Skinning using Voronoi Cells},
  author={Larionov, Egor and Santesteban, Igor and Chen, Hsiao-yu and Lin, Gene Wei-Chin and Herholz, Philipp and Goldade, Ryan and Kavan, Ladislav and Roble, Doug and Stuyck, Tuur},
  journal={Computer Graphics Forum (Eurographics)},
  year={2026},
  note={arXiv:2506.14714}
}

@article{xu2020rignet,
  title={RigNet: Neural Rigging for Articulated Characters},
  author={Xu, Zhan and Zhou, Yang and Kalogerakis, Evangelos and Landreth, Chris and Singh, Karan},
  journal=TOG,
  volume={39},
  number={4},
  pages={58:1--58:14},
  year={2020}
}

@inproceedings{guo2025makeitanimatable,
  title={Make-It-Animatable: An Efficient Framework for Authoring Animation-Ready 3D Characters},
  author={Guo, Zhiyang and Xiang, Jinxu and Ma, Kai and Zhou, Wengang and Li, Houqiang and Zhang, Ran},
  booktitle=CVPR,
  note={Highlight},
  year={2025}
}

@article{xu2025unirig,
  title={One Model to Rig Them All: Diverse Skeleton Rigging with {UniRig}},
  author={Zhang, Jia-Peng and Pu, Cheng-Feng and Guo, Meng-Hao and Cao, Yan-Pei and Hu, Shi-Min},
  journal=TOG,
  year={2025},
  note={SIGGRAPH 2025}
}

@article{song2025puppeteer,
  title={Puppeteer: Rig and Animate Your {3D} Models},
  author={Song, Chaoyue and Li, Xiu and Yang, Fan and Xu, Zhongcong and Wei, Jiacheng and Liu, Fayao and Feng, Jiashi and Lin, Guosheng and Zhang, Jianfeng},
  journal={NeurIPS},
  year={2025},
  note={Spotlight, arXiv:2508.10898}
}

@article{liu2025riganything,
  title={{RigAnything}: Template-Free Autoregressive Rigging for Diverse {3D} Assets},
  author={Liu, Isabella and Xu, Zhan and Wang, Yifan and Tan, Hao and Xu, Zexiang and Wang, Xiaolong and Su, Hao and Shi, Zifan},
  journal=TOG,
  year={2025},
  note={SIGGRAPH 2025, arXiv:2502.09615}
}

@inproceedings{huang2026physskin,
  title={{PhysSkin}: Real-Time and Generalizable Physics-Based Animation via Self-Supervised Neural Skinning},
  author={Lei, Yuanhang and Cheng, Tao and Li, Xingxuan and Zhao, Boming and Huang, Siyuan and Hu, Ruizhen and Chen, Peter Yichen and Bao, Hujun and Cui, Zhaopeng},
  booktitle=CVPR,
  year={2026},
  note={Highlight}
}

@misc{liu2025physrig,
  title={{PhysRig}: Differentiable Physics-Based Skinning and Rigging Framework for Realistic Articulated Object Modeling},
  author={Zhang, Hao and Xu, Haolan and Feng, Chun and Jampani, Varun and Ahuja, Narendra},
  year={2025},
  howpublished={ICCV 2025, arXiv:2506.20936}
}

@article{kerbl20233dgs,
  title={3D Gaussian Splatting for Real-Time Radiance Field Rendering},
  author={Kerbl, Bernhard and Kopanas, Georgios and Leimk{\"u}hler, Thomas and Drettakis, George},
  journal=TOG,
  volume={42},
  number={4},
  pages={139:1--139:14},
  year={2023}
}

@inproceedings{lei2024gart,
  title={GART: Gaussian Articulated Template Models},
  author={Lei, Jiahui and Wang, Yufu and Pavlakos, Georgios and Liu, Lingjie and Daniilidis, Kostas},
  booktitle=CVPR,
  year={2024}
}

@inproceedings{kocabas2024hugs,
  title={HUGS: Human Gaussian Splats},
  author={Kocabas, Muhammed and Chang, Jen-Hao Rick and Gabriel, James and Tuzel, Oncel and Ranjan, Anurag},
  booktitle=CVPR,
  year={2024}
}

@inproceedings{hu2024gauhuman,
  title={GauHuman: Articulated Gaussian Splatting from Monocular Human Videos},
  author={Hu, Shoukang and Hu, Tao and Liu, Ziwei},
  booktitle=CVPR,
  year={2024}
}

@inproceedings{li2024animatable,
  title={Animatable Gaussians: Learning Pose-Dependent Gaussian Maps for High-Fidelity Human Avatar Modeling},
  author={Li, Zhe and Zheng, Zerong and Wang, Lizhen and Liu, Yebin},
  booktitle=CVPR,
  year={2024}
}

@inproceedings{deitke2023objaverse,
  title={Objaverse: A Universe of Annotated 3D Objects},
  author={Deitke, Matt and Schwenk, Dustin and Salvador, Jordi and Weihs, Luca and Michel, Oscar and VanderBilt, Eli and Schmidt, Ludwig and Ehsani, Kiana and Kembhavi, Aniruddha and Farhadi, Ali},
  booktitle=CVPR,
  year={2023}
}

@inproceedings{deitke2023objaversexl,
  title={Objaverse-XL: A Universe of 10M+ 3D Objects},
  author={Deitke, Matt and Liu, Ruoshi and Wallingford, Matthew and Ngo, Huong and Michel, Oscar and Kusupati, Aditya and Fan, Alan and Laforte, Christian and Voleti, Vikram and Gadre, Samir Yitzhak and VanderBilt, Eli and Kembhavi, Aniruddha and Vondrick, Carl and Gkioxari, Georgia and Ehsani, Kiana and Schmidt, Ludwig and Farhadi, Ali},
  booktitle=NIPS,
  year={2023}
}

@article{loper2015smpl,
  title={SMPL: A Skinned Multi-Person Linear Model},
  author={Loper, Matthew and Mahmood, Naureen and Romero, Javier and Pons-Moll, Gerard and Black, Michael J.},
  journal=TOG,
  volume={34},
  number={6},
  pages={248:1--248:16},
  year={2015},
  note={SIGGRAPH Asia}
}

@inproceedings{xiang2024trellis,
  title={Structured 3D Latents for Scalable and Versatile 3D Generation},
  author={Xiang, Jianfeng and Lv, Zelong and Xu, Sicheng and Deng, Yu and Wang, Ruicheng and Zhang, Bowen and Chen, Dong and Tong, Xin and Yang, Jiaolong},
  booktitle=CVPR,
  year={2025},
  note={arXiv:2412.01506}
}

@inproceedings{li2023instant3d,
  title={Instant3D: Fast Text-to-3D with Sparse-View Generation and Large Reconstruction Model},
  author={Li, Jiahao and Tan, Hao and Zhang, Kai and Xu, Zexiang and Luan, Fujun and Xu, Yinghao and Hong, Yicong and Sunkavalli, Kalyan and Shakhnarovich, Greg and Bi, Sai},
  booktitle=ICLR,
  year={2024},
  note={arXiv:2311.06214, 2023}
}

@inproceedings{magnenat1988jointdependent,
  title={Joint-dependent local deformations for hand animation and object grasping},
  author={Magnenat-Thalmann, Nadia and Laperri{\`e}re, Richard and Thalmann, Daniel},
  booktitle={Graphics Interface},
  year={1988}
}

@article{ravi2020pytorch3d,
  title={Accelerating 3D Deep Learning with PyTorch3D},
  author={Ravi, Nikhila and Reizenstein, Jeremy and Novotny, David and Gordon, Taylor and Lo, Wan-Yen and Johnson, Justin and Gkioxari, Georgia},
  journal={arXiv preprint arXiv:2007.08501},
  year={2020}
}

@inproceedings{gupta2019lvis,
  title={{LVIS}: A Dataset for Large Vocabulary Instance Segmentation},
  author={Gupta, Agrim and Doll{\'a}r, Piotr and Girshick, Ross},
  booktitle=CVPR,
  year={2019}
}

@misc{arap,
  title={As-Rigid-As-Possible Surface Modeling (alias of sorkine2007arap)},
  note={See sorkine2007arap}
}

@inproceedings{poole2023dreamfusion,
  title={DreamFusion: Text-to-{3D} using {2D} Diffusion},
  author={Poole, Ben and Jain, Ajay and Barron, Jonathan T. and Mildenhall, Ben},
  booktitle=ICLR,
  year={2023}
}

@inproceedings{lin2023magic3d,
  title={{Magic3D}: High-resolution text-to-{3D} content creation},
  author={Lin, Chen-Hsuan and Gao, Jun and Tang, Luming and Takikawa, Towaki and Zeng, Xiaohui and Huang, Xun and Kreis, Karsten and Fidler, Sanja and Liu, Ming-Yu and Lin, Tsung-Yi},
  booktitle=CVPR,
  year={2023}
}

@inproceedings{liu2023zero123,
  title={Zero-1-to-3: Zero-shot one image to {3D} object},
  author={Liu, Ruoshi and Wu, Rundi and Van Hoorick, Basile and Tokmakov, Pavel and Zakharov, Sergey and Vondrick, Carl},
  booktitle=ICCV,
  year={2023}
}

@inproceedings{long2024wonder3d,
  title={Wonder3D: Single image to {3D} using cross-domain diffusion},
  author={Long, Xiaoxiao and Guo, Yuan-Chen and Lin, Cheng and Liu, Yuan and Dou, Zhiyang and Liu, Lingjie and Ma, Yuexin and Zhang, Song-Hai and Habermann, Marc and Theobalt, Christian and Wang, Wenping},
  booktitle=CVPR,
  year={2024}
}

@inproceedings{shi2024mvdream,
  title={{MVDream}: Multi-view diffusion for {3D} generation},
  author={Shi, Yichun and Wang, Peng and Ye, Jianglong and Mai, Long and Li, Kejie and Yang, Xiao},
  booktitle=ICLR,
  year={2024}
}

@article{nichol2022pointe,
  title={Point-{E}: A system for generating {3D} point clouds from complex prompts},
  author={Nichol, Alex and Jun, Heewoo and Dhariwal, Prafulla and Mishkin, Pamela and Chen, Mark},
  journal={arXiv preprint arXiv:2212.08751},
  year={2022}
}

@inproceedings{jun2023shape,
  title={Shap-{E}: Generating conditional {3D} implicit functions},
  author={Jun, Heewoo and Nichol, Alex},
  booktitle={arXiv:2305.02463},
  year={2023}
}

@inproceedings{gao2022get3d,
  title={{GET3D}: A generative model of high-quality {3D} textured shapes learned from images},
  author={Gao, Jun and Shen, Tianchang and Wang, Zian and Chen, Wenzheng and Yin, Kangxue and Li, Daiqing and Litany, Or and Gojcic, Zan and Fidler, Sanja},
  booktitle=NIPS,
  year={2022}
}

@inproceedings{mildenhall2020nerf,
  title={{NeRF}: Representing scenes as neural radiance fields for view synthesis},
  author={Mildenhall, Ben and Srinivasan, Pratul P. and Tancik, Matthew and Barron, Jonathan T. and Ramamoorthi, Ravi and Ng, Ren},
  booktitle=ECCV,
  year={2020}
}

@inproceedings{mueller2022instantngp,
  title={Instant Neural Graphics Primitives with a Multiresolution Hash Encoding},
  author={M{\"u}ller, Thomas and Evans, Alex and Schied, Christoph and Keller, Alexander},
  booktitle=TOG,
  year={2022}
}

@inproceedings{yang2024deformable,
  title={Deformable {3D} {G}aussians for High-Fidelity Monocular Dynamic Scene Reconstruction},
  author={Yang, Ziyi and Gao, Xinyu and Zhou, Wen and Jiao, Shaohui and Zhang, Yuqing and Jin, Xiaogang},
  booktitle=CVPR,
  year={2024}
}

@inproceedings{wu20244dgs,
  title={{4D} Gaussian Splatting for Real-Time Dynamic Scene Rendering},
  author={Wu, Guanjun and Yi, Taoran and Fang, Jiemin and Xie, Lingxi and Zhang, Xiaopeng and Wei, Wei and Liu, Wenyu and Tian, Qi and Wang, Xinggang},
  booktitle=CVPR,
  year={2024}
}

@inproceedings{xu2022morig,
  title={{MoRig}: Motion-aware Rigging of Character Meshes from Point Clouds},
  author={Xu, Zhan and Zhou, Yang and Yi, Li and Kalogerakis, Evangelos},
  booktitle={ACM SIGGRAPH Asia},
  year={2022}
}

@inproceedings{tian2024tada,
  title={{TADA}! Text-to-Animatable Digital Avatars},
  author={Liao, Tingting and Yi, Hongwei and Xiu, Yuliang and Tang, Jiaxiang and Huang, Yangyi and Thies, Justus and Black, Michael J.},
  booktitle={3DV},
  year={2024}
}

@inproceedings{mohr2003building,
  title={Building efficient, accurate character skins from examples},
  author={Mohr, Alex and Gleicher, Michael},
  booktitle=TOG,
  year={2003}
}

@inproceedings{wang2002multi,
  title={Multi-weight enveloping: least-squares approximation techniques for skin animation},
  author={Wang, Xiaohuan Corina and Phillips, Cary},
  booktitle={ACM SIGGRAPH/Eurographics SCA},
  year={2002}
}

@inproceedings{anguelov2005scape,
  title={{SCAPE}: shape completion and animation of people},
  author={Anguelov, Dragomir and Srinivasan, Praveen and Koller, Daphne and Thrun, Sebastian and Rodgers, Jim and Davis, James},
  booktitle=TOG,
  year={2005}
}

@inproceedings{li2017learning_face,
  title={Learning a model of facial shape and expression from {4D} scans},
  author={Li, Tianye and Bolkart, Timo and Black, Michael J. and Li, Hao and Romero, Javier},
  booktitle=TOG,
  year={2017}
}

@inproceedings{romero2017mano,
  title={Embodied hands: Modeling and capturing hands and bodies together},
  author={Romero, Javier and Tzionas, Dimitrios and Black, Michael J.},
  booktitle=TOG,
  year={2017}
}

@inproceedings{bouaziz2014projective,
  title={Projective dynamics: fusing constraint projections for fast simulation},
  author={Bouaziz, Sofien and Martin, Sebastian and Liu, Tiantian and Kavan, Ladislav and Pauly, Mark},
  booktitle=TOG,
  year={2014}
}

@inproceedings{solomon2011killing,
  title={As-Killing-As-Possible vector fields for planar deformation},
  author={Solomon, Justin and Ben-Chen, Mirela and Butscher, Adrian and Guibas, Leonidas},
  booktitle=CGF,
  year={2011}
}

@inproceedings{deformation2007embedded,
  title={Embedded deformation for shape manipulation},
  author={Sumner, Robert W. and Schmid, Johannes and Pauly, Mark},
  booktitle=TOG,
  year={2007}
}

@inproceedings{saito2021scanimate,
  title={{SCANimate}: Weakly supervised learning of skinned clothed avatar networks},
  author={Saito, Shunsuke and Yang, Jinlong and Ma, Qianli and Black, Michael J.},
  booktitle=CVPR,
  year={2021}
}

@inproceedings{chen2021snarf,
  title={{SNARF}: Differentiable forward skinning for animating non-rigid neural implicit shapes},
  author={Chen, Xu and Zheng, Yufeng and Black, Michael J. and Hilliges, Otmar and Geiger, Andreas},
  booktitle=ICCV,
  year={2021}
}

@inproceedings{peng2021animatablenerf,
  title={Animatable Neural Radiance Fields for Modeling Dynamic Human Bodies},
  author={Peng, Sida and Dong, Junting and Wang, Qianqian and Zhang, Shangzhan and Shuai, Qing and Zhou, Xiaowei and Bao, Hujun},
  booktitle=ICCV,
  year={2021}
}

@inproceedings{weng2022humannerf,
  title={{HumanNeRF}: Free-viewpoint Rendering of Moving People from Monocular Video},
  author={Weng, Chung-Yi and Curless, Brian and Srinivasan, Pratul P. and Barron, Jonathan T. and Kemelmacher-Shlizerman, Ira},
  booktitle=CVPR,
  year={2022}
}

@inproceedings{su2021anerf,
  title={{A-NeRF}: Articulated neural radiance fields for learning human shape, appearance, and pose},
  author={Su, Shih-Yang and Yu, Frank and Zollh{\"o}fer, Michael and Rhodin, Helge},
  booktitle=NIPS,
  year={2021}
}

@inproceedings{zheng2022imavatar,
  title={{IMAvatar}: Implicit morphable head avatars from videos},
  author={Zheng, Yufeng and Abrevaya, Victoria Fern{\'a}ndez and B{\"u}hler, Marcel C. and Chen, Xu and Black, Michael J. and Hilliges, Otmar},
  booktitle=CVPR,
  year={2022}
}

@article{shoemake1985slerp,
  title={Animating rotation with quaternion curves},
  author={Shoemake, Ken},
  journal={ACM SIGGRAPH Computer Graphics},
  volume={19},
  number={3},
  pages={245--254},
  year={1985}
}

@article{karcher1977riemannian,
  title={{Riemannian} center of mass and mollifier smoothing},
  author={Karcher, Hermann},
  journal={Communications on Pure and Applied Mathematics},
  volume={30},
  number={5},
  pages={509--541},
  year={1977}
}

@book{absil2008optimization,
  title={Optimization Algorithms on Matrix Manifolds},
  author={Absil, P.-A. and Mahony, R. and Sepulchre, R.},
  publisher={Princeton University Press},
  year={2008}
}

@article{moakher2002mean,
  title={Means and averaging in the group of rotations},
  author={Moakher, Maher},
  journal={SIAM Journal on Matrix Analysis and Applications},
  volume={24},
  number={1},
  pages={1--16},
  year={2002}
}

@article{pennec2006intrinsic,
  title={Intrinsic statistics on {Riemannian} manifolds: basic tools for geometric measurements},
  author={Pennec, Xavier},
  journal={Journal of Mathematical Imaging and Vision},
  volume={25},
  number={1},
  pages={127--154},
  year={2006}
}

@inproceedings{chen2020simclr,
  title={A simple framework for contrastive learning of visual representations},
  author={Chen, Ting and Kornblith, Simon and Norouzi, Mohammad and Hinton, Geoffrey},
  booktitle={ICML},
  year={2020}
}

@inproceedings{he2020moco,
  title={Momentum contrast for unsupervised visual representation learning},
  author={He, Kaiming and Fan, Haoqi and Wu, Yuxin and Xie, Saining and Girshick, Ross},
  booktitle=CVPR,
  year={2020}
}

@inproceedings{caron2021dino,
  title={Emerging properties in self-supervised vision transformers},
  author={Caron, Mathilde and Touvron, Hugo and Misra, Ishan and J{\'e}gou, Herv{\'e} and Mairal, Julien and Bojanowski, Piotr and Joulin, Armand},
  booktitle=ICCV,
  year={2021}
}

@inproceedings{he2022mae,
  title={Masked autoencoders are scalable vision learners},
  author={He, Kaiming and Chen, Xinlei and Xie, Saining and Li, Yanghao and Doll{\'a}r, Piotr and Girshick, Ross},
  booktitle=CVPR,
  year={2022}
}

@inproceedings{kingma2015adam,
  title={{Adam}: A method for stochastic optimization},
  author={Kingma, Diederik P. and Ba, Jimmy},
  booktitle=ICLR,
  year={2015}
}

@inproceedings{sun2020testtime,
  title={Test-time training with self-supervision for generalization under distribution shifts},
  author={Sun, Yu and Wang, Xiaolong and Liu, Zhuang and Miller, John and Efros, Alexei A. and Hardt, Moritz},
  booktitle={ICML},
  year={2020}
}

@inproceedings{wang2021tent,
  title={Tent: Fully test-time adaptation by entropy minimization},
  author={Wang, Dequan and Shelhamer, Evan and Liu, Shaoteng and Olshausen, Bruno and Darrell, Trevor},
  booktitle=ICLR,
  year={2021}
}

@inproceedings{chang2015shapenet,
  title={{ShapeNet}: An Information-Rich {3D} Model Repository},
  author={Chang, Angel X. and Funkhouser, Thomas and Guibas, Leonidas and Hanrahan, Pat and Huang, Qixing and Li, Zimo and Savarese, Silvio and Savva, Manolis and Song, Shuran and Su, Hao and others},
  booktitle={arXiv:1512.03012},
  year={2015}
}

@inproceedings{mahmood2019amass,
  title={{AMASS}: Archive of motion capture as surface shapes},
  author={Mahmood, Naureen and Ghorbani, Nima and Troje, Nikolaus F. and Pons-Moll, Gerard and Black, Michael J.},
  booktitle=ICCV,
  year={2019}
}

@article{wilcoxon1945,
  title={Individual comparisons by ranking methods},
  author={Wilcoxon, Frank},
  journal={Biometrics Bulletin},
  volume={1},
  number={6},
  pages={80--83},
  year={1945}
}

@inproceedings{taubin1995signal,
  title={A signal processing approach to fair surface design},
  author={Taubin, Gabriel},
  booktitle={SIGGRAPH},
  year={1995}
}

@inproceedings{desbrun1999implicit,
  title={Implicit fairing of irregular meshes using diffusion and curvature flow},
  author={Desbrun, Mathieu and Meyer, Mark and Schr{\"o}der, Peter and Barr, Alan H.},
  booktitle={SIGGRAPH},
  year={1999}
}

@inproceedings{le2014robust,
  title={Robust and accurate skeletal rigging from mesh sequences},
  author={Le, Binh Huy and Deng, Zhigang},
  booktitle=TOG,
  year={2014}
}

@inproceedings{le2012smooth,
  title={Smooth skinning decomposition with rigid bones},
  author={Le, Binh Huy and Deng, Zhigang},
  booktitle=TOG,
  year={2012}
}

@inproceedings{james2005skinning,
  title={Skinning mesh animations},
  author={James, Doug L. and Twigg, Christopher D.},
  booktitle=TOG,
  year={2005}
}

@inproceedings{lee2014enhanced,
  title={Enhanced Dual Quaternion Skinning for Production Use},
  author={Lee, Gene S. and Lin, Andy and Schiller, Matt and Peters, Scott and McLaughlin, Mark and Hanner, Frank},
  booktitle={ACM SIGGRAPH 2013 Talks},
  year={2013},
  publisher={ACM},
  note={Walt Disney Animation Studios; used in production on \emph{Frozen}}
}
